\documentclass[aps,pra,reprint,amsmath,amssymb,superscriptaddress]{revtex4-2}

\usepackage{amsmath}
\usepackage{amssymb}
\usepackage{mathtools}
\usepackage{braket}
\usepackage{graphicx}
\usepackage{xcolor}

\usepackage[normalem]{ulem}

\usepackage{hyperref}
\hypersetup{colorlinks=true,linkcolor=blue,citecolor=blue,urlcolor=blue}

\newcounter{algocount}
\newenvironment{algobox}[1]{\begin{figure}[!htbp]\refstepcounter{algocount}%
  \hrule height 0.8pt\vspace{3pt}\noindent\parbox{\columnwidth}{\centering\textbf{Algorithm~\thealgocount:}\\ #1}\par
  \vspace{3pt}\hrule\vspace{2pt}}{\par\vspace{3pt}\hrule height 0.8pt\end{figure}}

\begin{document}

\title{Orthogonal quantum Krylov diagonalization with time evolution and
its relation to quantum phase estimation}

\author{Alexandre Perrin}
\email{alexandre.perrin.1@u-bordeaux.fr}
\affiliation{Universit\'e de Bordeaux, CNRS, LOMA, UMR 5798, F-33400 Talence, France}
\author{J\'er\'emie Messud}
\affiliation{TotalEnergies, 2 place Jean Millier, 92078 Paris La D\'efense Cedex, France}
\author{S\'ebastien Burdin}
\affiliation{Universit\'e de Bordeaux, CNRS, LOMA, UMR 5798, F-33400 Talence, France}
\author{Matthieu Sauban\`ere}
\email{matthieu.saubanere@cnrs.fr}
\affiliation{Universit\'e de Bordeaux, CNRS, LOMA, UMR 5798, F-33400 Talence, France}

\begin{abstract}
Quantum Krylov diagonalization (QKD) is a candidate for ground-state
energy estimation on early fault-tolerant quantum computers, but suffers
from an ill-conditioned generalized eigenvalue problem. Orthogonal QKD
(OQKD) overcomes this challenge by preparing orthonormal Lanczos vectors, at the price of
a block encoding of the Hamiltonian $H$. In this paper we propose an
implementation of OQKD in which the only quantum operation is the unitary propagator $U=e^{-i\tau H}$. Applied to $U$ instead of $H$, the Lanczos construction is driven by
the Szeg\H{o} recursion for orthogonal polynomials on the unit circle,
with one complex expectation value per iteration. We call this approach
orthogonal quantum Szeg\H{o} diagonalization (OQSD).
Interestingly, we show that
quantum phase estimation (QPE)
can be related to an OQSD
recursion evaluated as if the time-evolved
states were orthonormal, and that its outcome probabilities depend on
the same spectral moments as the Szeg\H{o} recursion.
Practically, we show that a few iterations of OQSD can prepare a QPE initial state that reduces the total time of QPE by a factor
of ten to a few hundred on a 14-site Hubbard chain and a $4\times6$
$J_1$-$J_2$ model, without prior knowledge of the ground-state energy.
OQSD and real-time QKD, which use the same propagator, are
complementary: OQSD needs no threshold on small overlap-matrix eigenvalues and converges with shallower circuits, down to
ground-state weights of $10^{-20}$, with a number of shots that can approach the $w_0^{-1}$ scaling of QPE, whereas real-time QKD needs fewer
shots when the circuit depth is not limited.
\end{abstract}

\maketitle

\section{Introduction}
\label{sec:intro}

Ground-state energy estimation of fermionic systems is a central target of quantum
computing. Quantum phase estimation (QPE)~\cite{Kitaev1995,Cleve1998}
and its early fault-tolerant, statistical
variants~\cite{Somma2019,OBrien2019,Lin2022,Wan2022,Ding2023,Ni2023,Ding2024}
extract eigenphases from controlled time evolution, but their cost grows
as an inverse power of the weight $w_0=|\braket{E_0|\Phi_0}|^2$, where $\ket{E_0}$ is the (exact)
ground state and $\ket{\Phi_0}$ the QPE initial state.
Of the order of $w_0^{-1}$ repetitions of standard QPE
are required to sample the ground-state eigencomponent,
while reliably identifying its eigenphase also depends
on the finite-resolution QPE probability distribution~\cite{MessudSennane2026}.
Statistical phase estimation methods typically exhibit
a sampling cost scaling as $w_0^{-2}$ in the considered
regimes~\cite{Oumarou2026}.
However, this weight tends to decrease exponentially with
system size for initial states $\ket{\Phi_0}$ obtainable in polynomial classical time (orthogonality
catastrophe~\cite{Anderson1967,Tubman2018,Lee2023,Louvet2026}), which
questions the scalability of QPE-based approaches toward realistic
systems. The cost of QPE can be reduced by raising this weight, called the filtered QPE approach,
for instance using a polynomial filter of the Hamiltonian applied to
$\ket{\Phi_0}$~\cite{Lin2020,Lin2020b,Dong2022,Lee2026}, or by amplitude
amplification~\cite{Brassard2002}, at the price of deeper circuits.
Another option would be to use a filter related to Krylov methods: the Ritz vector of the
ground state is a polynomial of the Hamiltonian applied to
$\ket{\Phi_0}$, which can be prepared on a quantum processor by quantum
signal processing~\cite{Oumarou2025,OQKD2026,Park2026} and used as the
initial state of QPE~\cite{Lee2026,OQKD2026}. In filtered QPE, Krylov
filters built from moments of the Hamiltonian or the propagator
reduce the total runtime of QPE by more than two orders of magnitude on
Fermi-Hubbard models~\cite{Lee2026}, which is promising.

Krylov methods are also used on their own, as quantum subspace
methods~\cite{Motta2024}.
They converge exponentially with the Krylov subspace
dimension, with a rate that depends on the spectral gap, and only require repeated applications
of a fixed operator to a reference state~\cite{Lanczos1950,Saad2011},
and they have been recently demonstrated on large quantum
processors~\cite{Yoshioka2025,Cobos2026,Mirzakhani2026}. Most quantum Krylov algorithms
build a non-orthogonal basis, measure on a quantum processor overlaps and Hamiltonian
matrix elements in that basis, and then solve classically a generalized eigenvalue problem~\cite{Parrish2019,Stair2020,Cortes2022,Klymko2022,Shen2023}.
The basis can be made of imaginary-time or filtered
states~\cite{Motta2020,Seki2021,Cohn2021,Zhang2024}, Chebyshev
states~\cite{Kirby2023}, states built from Hermitian functions of the propagator~\cite{Asthana2025}, or, most often, time-evolved states
$\ket{\Phi_k}=e^{-ik\Delta t H}\ket{\Phi_0}$, with $\Delta t$ a time step. We call the latter real-time quantum Krylov
diagonalization (real-time QKD). In all cases the condition number of the overlap matrix, which measures the
non-orthogonality of the Krylov vectors $\ket{\Phi_k}$, grows exponentially
with the size of the basis. Its smallest eigenvalues then fall
below the statistical noise on the measured matrix elements, which the
generalized eigenvalue problem amplifies. This noise must be controlled
by regularization, typically by discarding the eigenvalues of the
overlap matrix below a threshold
$\delta$~\cite{Epperly2022,Kirby2024,Lee2024,Cobos2026,Jain2026}, or by a variational regularization of the Krylov basis~\cite{Perrin2026}, in the spirit of the variational subspace construction of
Ref.~\cite{Akande2025}. However, thresholding
limits the attainable accuracy and increases the number of iterations
and of measurements needed. It also makes the method sensitive to $w_0$:
in the available error bounds, the weight must exceed a multiple of the
threshold, and the noise contribution to the energy error grows as an
inverse power of $w_0$, for instance as $w_0^{-1}$~\cite{Epperly2022,Kirby2024}. The noise must then decrease at least in
proportion to $w_0$, and the number of samples grows at least as
$w_0^{-2}$, as for statistical QPE~\cite{Oumarou2026}. Real-time QKD
can avoid controlled evolutions and halve the evolution time for
Hamiltonians with a time-reversal symmetry, but the threshold
remains~\cite{Mariella2026,Cobos2026}.

In orthogonal quantum Krylov diagonalization (OQKD)~\cite{OQKD2026}, the Lanczos vectors are prepared
directly on a quantum processor, based on polynomials of the Hamiltonian implemented using generalized quantum signal processing (GQSP)~\cite{Low2019,Gilyen2019,Martyn2021,Motlagh2024} on a block encoding of $H$. Only Hamiltonian expectation values are measured (the overlap matrix being the identity because the vectors are orthonormal), and the classical computer updates the coefficients of the three-term Lanczos recursion. The price is a post-selection whose success
probability decreases with the number of iterations, a cost that is rarely counted for block-encoding methods~\cite{Ladhari2026}. A block encoding
is, however, not the building block on which early fault-tolerant
algorithms usually rely: they are formulated in terms of time evolution,
controlled or not~\cite{Lin2022,Dong2022,Ding2023}, as exemplified by
the hardware demonstrations of real-time
QKD~\cite{Yoshioka2025,Cobos2026}. A block encoding requires additional
ancilla qubits and multi-controlled operations, whereas a propagator
can be implemented by product formulas with at most one control
qubit~\cite{Dong2022,Childs2021}.

In this work we propose an OQKD-inspired implementation more suited to early fault-tolerant quantum computers, in which the propagator
$U=e^{-i\tau\widetilde H}$ of the rescaled Hamiltonian $\widetilde H$ is the only quantum operation applied to the
system. The
construction follows the Lanczos recursion of the unitary operator
itself, given by the Szeg\H{o} recursion for orthogonal polynomials on
the unit circle~\cite{Szego1939,Simon2005,Gragg1993}. We call the
resulting method orthogonal quantum Szeg\H{o} diagonalization (OQSD).
The same recursion has recently been used in a moment-based setting,
quantum Szeg\H{o} quadrature~\cite{Kirby2025}, where the Krylov matrices
are built from measured moments $\braket{\Phi_0|U^k|\Phi_0}$ and the
overlap matrix is regularized classically. In that work, the preparation of
orthonormal vectors on a quantum processor was discarded as requiring
complex circuits~\cite{Zhang2021}. In OQSD, the two-term Szeg\H{o}
recursion reduces this preparation to a single GQSP polynomial of degree
$n$ per Krylov vector. A related moment-based Arnoldi method on the
propagator was proposed for Green's functions~\cite{Nelson2026}. There,
the propagator avoids the growth of the block-encoding subnormalization
with the iteration depth, and a formulation in orthogonal polynomials
preserves the Hessenberg structure of the projected matrix in finite
precision.

Our main results are the following.
First, we formally link OQSD with QPE, showing that
QPE can be related to
OQSD evaluated as if the time-evolved states were
orthonormal, i.e.\ with all recursion coefficients set to zero, and that
the QPE outcome probabilities depend on the same spectral moments as
the Szeg\H{o} recursion.
Second, OQSD provides the Ritz vector without needing a threshold on small overlap-matrix eigenvalues and with the
propagator only. Used as the initial state of QPE, it reduces the total
time of QPE by a factor of about ten to a few hundred on a Hubbard chain
and on a frustrated $J_1$-$J_2$ model, without prior knowledge of the
ground-state energy or of the gap, comparable to the gains reported with
Krylov filters built from moments~\cite{Lee2026}. Third, OQSD and real-time QKD, which use the same propagator, are
complementary. OQSD needs no threshold on small overlap-matrix eigenvalues and converges with shallower
circuits, down to ground-state weights of $10^{-20}$, whereas real-time
QKD, which pays only for the well-conditioned directions of the Krylov
basis, needs fewer shots when the circuit depth is not limited.

The paper is organized as follows. Section~\ref{sec:setting} presents
OQSD: the replacement of the block encoding by the propagator, the
Szeg\H{o} recursion, the measurements, and the resulting number of
shots. Section~\ref{sec:qpe} establishes the relation with QPE, and
Sec.~\ref{sec:prep} the preparation of the initial state of QPE with
Krylov methods. Section~\ref{sec:numerics} compares OQSD with OQKD and
real-time QKD on two benchmarks, and Sec.~\ref{sec:discussion}
discusses when OQSD is preferable and concludes.

\section{Orthogonal quantum Szeg\H{o} diagonalization}
\label{sec:setting}

\paragraph*{From OQKD to the propagator.}
We consider the rescaled Hamiltonian $\widetilde H=(H-c)/\Omega$, where
$c$ is the center and $\Omega$ the half-width of a window containing the
spectrum. In OQKD~\cite{OQKD2026}, the Lanczos vectors
$\ket{q_n}=P_n(\widetilde H)\ket{\Phi_0}$ are orthonormal, and their
polynomials obey the three-term recursion
\begin{equation}
    \beta_{n+1}P_{n+1}(x)=(x-\alpha_n)P_n(x)-\beta_nP_{n-1}(x),
    \label{eq:three_term}
\end{equation}
with $\alpha_n=\braket{\widetilde H}_n$,
$\beta_{n+1}^2=\braket{\widetilde H^2}_n-\alpha_n^2-\beta_n^2$, and
$\braket{O}_n=\braket{q_n|O|q_n}$. Each $\ket{q_n}$ is prepared using
GQSP~\cite{Motlagh2024} on the
qubitized walk operator related to $\widetilde H$~\cite{Low2019}, followed by
post-selection. The measured $\braket{\widetilde H}_n$ and
$\braket{\widetilde H^2}_n$ are used to update the coefficients
$\alpha_n$ and $\beta_n$, and the energy is obtained by diagonalizing
the tridiagonal Lanczos matrix $T$, with diagonal elements $\alpha_n$
and off-diagonal elements $\beta_n$.

\begin{figure}[t]
    \centering
    \includegraphics[width=\columnwidth]{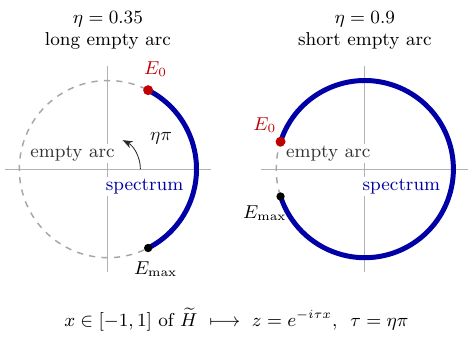}
    \caption{Spectrum of $U=e^{-i\tau\widetilde H}$ on the unit circle
    for two values of $\eta$. Thick line: arc occupied by the
    eigenvalues, from the ground state $E_0$ to the highest level
    $E_{\max}$. Dashed: empty arc, which carries no eigenvalue.}
    \label{fig:circle}
\end{figure}

Since $\widetilde H$ and the propagator
\begin{equation}
    U=e^{-i\tau\widetilde H},\qquad \tau=\eta\pi,\qquad 0<\eta<1,
    \label{eq:U}
\end{equation}
have the same eigenvectors, the walk of $\widetilde H$ can be replaced by
$U$. An eigenvalue $x_\ell\in[-1,1]$ of $\widetilde H$ becomes an eigenvalue
$z_\ell=e^{-i\tau x_\ell}$ of $U$, with $z_0$ corresponding to the ground state. 
The spectrum of $U$ occupies a number of points on the arc
$|\arg z|\leq\eta\pi$, and the rest of the circle, of angular width
$2\pi(1-\eta)$, carries no eigenvalue. We call it the empty arc
(Fig.~\ref{fig:circle}). A polynomial
\begin{equation}
\label{eq:P_LCU}
Q(U)=\sum_k c_k U^k,
\end{equation}
acts on an eigenstate of $U$ as a
multiplication by $Q(z_\ell)$.
GQSP on $U$
implements $Q(U)/\Lambda$ for any normalization factor $\Lambda\geq\max_{|z|=1}|Q(z)|$, with
one ancilla and one controlled-$U$ per degree $k$, and the post-selection
succeeds with probability $\|Q(U)\ket{\Phi_0}\|^2/\Lambda^2$, i.e.\
$\Lambda^{-2}$ for a normalized vector $Q(U)\ket{\Phi_0}$. We use
$\Lambda=\sum_k|c_k|$, which is the $1$-norm of the linear combination
of unitaries in Eq. (\ref{eq:P_LCU})~\cite{Childs2017} and represents an upper bound on the smallest admissible normalization factor, see Appendix~\ref{app:gqsp}.

\paragraph*{Szeg\H{o} recursion.}
\label{sec:unitary}
We look for the analogue of the Lanczos recursion for the unitary and
non-Hermitian operator $U$, i.e.\ for orthonormal vectors
\begin{equation}
    \ket{q_n}=Q_n(U)\ket{\Phi_0},\qquad
    Q_n(z)=\sum_{k=0}^{n}c_{nk}z^k ,
    \label{eq:qn}
\end{equation}
that span the same space as $U^k\ket{\Phi_0}$, $k\leq n$. As in the
Lanczos algorithm, they are obtained by applying the operator to the
last vector and orthogonalizing against the previous ones, which leads to
\begin{equation}
    h_{n+1,n}\ket{q_{n+1}}=U\ket{q_n}-\sum_{j=0}^{n}h_{jn}\ket{q_j},
    \label{eq:arnoldi}
\end{equation}
with $h_{jn}=\braket{q_j|U|q_n}$ and $h_{n+1,n}>0$ fixed by the
normalization. This is the Arnoldi recursion. For a Hermitian operator,
$h_{jn}=0$ for $j<n-1$ and Eq.~\eqref{eq:arnoldi} reduces to the
three-term recursion~\eqref{eq:three_term}. Since $U$ is not Hermitian,
all $n+1$ terms of the sum are present in general: the Hessenberg matrix $h$, with $h_{jn}$ coefficients, has a full upper triangle (upper
Hessenberg form). On a quantum processor, iteration $n$ would then require
$n+1$ matrix elements, $n$ of them between two different prepared
states.

Unitarity gives a shorter recursion~\cite{Szego1939,Simon2005,Gragg1993}:
the sum in Eq.~\eqref{eq:arnoldi} is proportional to the single
vector,
\begin{equation}
    \sum_{j=0}^{n}h_{jn}\ket{q_j}=\overline{a_n}\,\ket{q_n^*},
    \qquad \ket{q_n^*}=Q_n^*(U)\ket{\Phi_0},
    \label{eq:collapse}
\end{equation}
where $Q_n^*(z)=\sum_{k=0}^{n}\overline{c_{n,n-k}}\,z^k$ is the reversed
polynomial, i.e.\ $Q_n$ with its coefficients conjugated and in
reverse order.
Equivalently, $\overline{a_n}=\braket{q_n^*|U|q_n}$.
We use a standard notation for orthogonal polynomials on the
unit circle~\cite{Simon2005}. As a consequence, the $n+1$ matrix elements at iteration $n$ can be
replaced by one complex number $a_n$, and $\ket{q_n^*}$ is updated
together with $\ket{q_n}$:
\begin{equation}
    \begin{aligned}
    \rho_n\ket{q_{n+1}}&=U\ket{q_n}-\overline{a_n}\,\ket{q_n^*},\\
    \rho_n\ket{q_{n+1}^*}&=\ket{q_n^*}-a_n\,U\ket{q_n},
    \end{aligned}
    \qquad \rho_n=\sqrt{1-|a_n|^2},
    \label{eq:szego}
\end{equation}
with $\ket{q_0}=\ket{q_0^*}=\ket{\Phi_0}$.
If $\rho_n=0$, i.e.\ $|a_n|^2=1$, the Krylov subspace is invariant under $U$ and the recursion terminates.
This is the Szeg\H{o}
recursion, and the $Q_n$ are the orthonormal polynomials on the unit
circle for the spectral measure of $\ket{\Phi_0}$, i.e.\ the measure
that puts the weight $w_\ell=|\braket{E_\ell|\Phi_0}|^2$ of
$\ket{\Phi_0}$ on each eigenstate $\ket{E_\ell}$ of $U$ at the
corresponding eigenvalue $z_\ell$:
$\sum_\ell w_\ell\,\overline{Q_m(z_\ell)}\,Q_n(z_\ell)=\delta_{mn}$.
Like the three-term recursion of Lanczos, the Szeg\H{o} recursion has a fixed
length and one complex number per iteration, the Verblunsky coefficient
$a_n$, $|a_n|<1$. The coefficients $a_k$ with $k<n$ vanish
if and only if all the states $U^k\ket{\Phi_0}$ with $k\le n$ are orthonormal.
The $a_n$ determine the whole Arnoldi matrix of
Eq.~\eqref{eq:arnoldi}~\cite{Gragg1993,Simon2005},
\begin{equation}
    h_{jn}=-\overline{a_n}\,a_{j-1}\prod_{m=j}^{n-1}\rho_m\quad(j\leq n),
    \qquad h_{n+1,n}=\rho_n,
    \label{eq:hessenberg}
\end{equation}
with $a_{-1}\equiv-1$. The  matrix $h$ thus plays for OQSD the
role of the matrix $T$ for OQKD, and the coefficients $a_n$ of OQSD that of the coefficients $(\alpha_n,\beta_n)$ of OQKD. A
two-sided (bi-orthogonal) Lanczos recursion on
$U$ would also give a three-term recursion, but it builds two
bi-orthogonal sequences instead of one orthonormal sequence: it can
break down, and its coefficients are overlaps between two
different prepared states. The Szeg\H{o} recursion uses the unitarity of
$U$ to keep a single orthonormal sequence and one expectation value per
iteration.

\begin{algobox}{Orthogonal quantum Szeg\H{o} diagonalization (OQSD)}
\label{alg:szego}
\begin{enumerate}
\item \textbf{Initialization}:
  \begin{enumerate}
  \item Start from the reference state
  \[
    \ket{q_0}=\ket{q_0^*}=\ket{\Phi_0},\qquad Q_0=Q_0^*=1 .
  \]
  \item Set $a_{-1}=-1$ and the precision $\sigma=\varepsilon\tau/\Omega$.
  \end{enumerate}
\item \textbf{Iterations}:\\
  For $n=0,1,\dots,n_{\max}-1$:
  \begin{enumerate}
  \item Compute classically the normalization and the GQSP angles of
  $Q_n/\Lambda_n$, see Appendix~\ref{app:gqsp},
  \[
    \Lambda_n=\sum_{k\le n}|c_{nk}| .
  \]
  \item On a quantum processor, repeat until about $2/\sigma^2$
  accepted samples for the real part of $m_n$, and as many for its
  imaginary part:
    \begin{enumerate}
    \item Prepare $\ket{0}\ket{\Phi_0}$ and apply the GQSP circuit,
    with $n$ controlled-$U$.
    \item Measure the ancilla and keep the run if it is in $\ket{0}$
    (probability $\Lambda_n^{-2}$). The system is then in $\ket{q_n}$.
    \item Apply the Hadamard test of $U$ (one controlled-$U$), which
    samples the real or imaginary part of
    \[
      m_n=\braket{q_n|U|q_n} .
    \]
    \end{enumerate}
  \item Update the recursion classically,
  \[
    a_n=-\frac{\overline{m_n}}{\overline{a_{n-1}}},\qquad
    \rho_n=\sqrt{1-|a_n|^2},
  \]
  \[
    Q_{n+1}(z)=\frac{zQ_n(z)-\overline{a_n}Q_n^*(z)}{\rho_n},
  \]
  \[
    Q_{n+1}^*(z)=\frac{Q_n^*(z)-a_nzQ_n(z)}{\rho_n}.
  \]
  \item Diagonalize the $(n+1)\times(n+1)$ truncation $h^{(n)}$ of $h$,
  Eq.~\eqref{eq:hessenberg}, and read off from its eigenvalues $z_j^{(n)}$
  \[
    E_n=c-\frac{\Omega}{\tau}
    \max_{0 \leq j \leq n} \arg z_j^{(n)}.
  \]
  \end{enumerate}
\end{enumerate}
\end{algobox}

\paragraph*{Algorithm.}
Applied on a quantum processor, Eq.~\eqref{eq:szego} defines OQSD,
summarized in Algorithm~\ref{alg:szego}. The diagonal of
Eq.~\eqref{eq:hessenberg} is an expectation value on the prepared state,
\begin{equation}
    m_n\equiv\braket{q_n|U|q_n}=-\overline{a_n}\,a_{n-1},
    \label{eq:diag}
\end{equation}
which is a standard property of orthogonal polynomials on the unit
circle~\cite{Gragg1993,Simon2005}. At each iteration, the classical computer
computes the GQSP angles of $Q_n/\Lambda_n$, a quantum processor
prepares $\ket{q_n}$ and measures $m_n$ by a Hadamard test. The classical computer deduces
$a_n=-\overline{m_n}/\overline{a_{n-1}}$ and updates $Q_n$ and
$Q_n^*$ with Eq.~\eqref{eq:szego}
(multiplication by $U$ amounts to shifting the coefficients of $Q_n(U)$ by one power of $U$).
This update requires $a_{n-1}\neq0$. If $a_{n-1}=0$, which can happen
before the recursion terminates, $m_n$ vanishes whatever $a_n$, and
$a_n$ can then be obtained from $\overline{a_n}=\braket{q_n^*|U|q_n}$,
an overlap between two prepared states. The effect of a small
$|a_{n-1}|$ is discussed below. Otherwise, the state
$\ket{q_n^*}$ never has to be prepared, since only its polynomial
$Q_n^*$ enters the update (and not expectation values computed from it). In OQSD, one complex expectation value $\braket{q_n|U|q_n}$ per iteration replaces the $\braket{\widetilde H}_n$ and $\braket{\widetilde H^2}_n$ of
OQKD.

\paragraph*{Readout.}
The energy is read from the Ritz values
$z_j^{(n)}$ defined as the eigenvalues of the $(n+1)\times(n+1)$ truncation of $h$, $h^{(n)}=[h_{kl}]_{k,l=0,...,n}$. They satisfy for $0 \leq j \leq n$
\begin{equation}
h^{(n)}{v}_j^{(n)}=z_j^{(n)}{v}_j^{(n)},
\label{eq:ritz}
\end{equation}
where ${v}_j^{(n)}$ is the corresponding right Ritz eigenvector.
The ground state has the largest
argument,
\begin{equation}
    E_n=c-\frac{\Omega}{\tau}
    \max_{0 \leq j \leq n} \arg z_j^{(n)},
    \label{eq:readout}
\end{equation}
since
$z_j^{(n)}=|z_j^{(n)}|e^{-i\tau x_j^{(n)}}$,
where
$x_j^{(n)}=-\arg z_j^{(n)} /\tau$ is the corresponding Ritz estimate of
an eigenvalue of $\widetilde H$:
a lower energy gives a larger argument, the
reverse of the usual convention of QPE. An error on the phase is
multiplied by $\Omega/\tau$ in the energy, so the precision required on
$m_n$ is $\sigma=\varepsilon\tau/\Omega$, proportional to $\tau=\eta\pi$.
A small filling fraction $\eta$ therefore costs more shots for two
reasons, a higher required precision and a faster growth of the
normalization $\Lambda_n$ (Sec.~\ref{sec:recursion_alone}), although it
converges in fewer iterations. The division by $a_{n-1}$ amplifies the
statistical error on $a_n$ when $|a_{n-1}|$ is small, but the energy
error stays of the order of the noise on $m_n$
(Sec.~\ref{sec:recursion_alone}). The truncated matrix $h^{(n)}$ is a
projection of $U$ and is not unitary,
since $U\ket{q_n}$ has a component $\rho_n$ outside the first $n+1$
vectors. Its eigenvalues $z_j^{(n)}$, the zeros of $Q_{n+1}$, lie strictly inside
the unit disk, and $E_n$ is not a variational upper bound: before
convergence, $E_n$ can fall below $E_0$. Note that replacing the last
coefficient $a_n$ by a number of unit modulus makes the truncated matrix
$h^{(n)}$ unitary, with eigenvalues on the unit circle~\cite{Jones1989,Simon2007}.
This unitary truncation is that of the isometric Arnoldi
method~\cite{Gragg1993} used in Ref.~\cite{Kirby2025}. Choosing this
number so that one eigenvalue lies in the middle of the empty arc
removes the readouts below $E_0$, see Appendix~\ref{app:eta_one}.

\paragraph*{Number of shots and conditioning.}
As in Ref.~\cite{OQKD2026}, OQSD is run up to the first number of iterations
$D_\varepsilon$, i.e.\ the depth in calls to $U$, at which the energy error is below $\varepsilon$. Each
measured quantity is needed to a precision $\sigma$, i.e.\ about
$1/\sigma^2$ accepted samples, each costing $\Lambda_n^2$ executions,
leading to the number of shots required to reach the accuracy
$\varepsilon$:
\begin{equation}
    N_{\mathrm{shots}}(\varepsilon)
    =\frac{1}{\sigma^2}\sum_{n<D_\varepsilon}\Lambda_n^2 ,
    \label{eq:shots}
\end{equation}
with $\sigma=\varepsilon\tau/\Omega$ for OQSD and $\sigma=\varepsilon/\Omega$
for OQKD. Note that amplitude amplification~\cite{Brassard2002} can be
used to trade the $\Lambda_n^2$ repetitions for circuits $\Lambda_n$
times deeper.

In contrast, non-orthogonal Krylov methods measure the overlap matrix
$S_n=[\braket{b_j|b_k}]_{j,k\leq n}$ of a basis $\{\ket{b_0},\dots,\ket{b_n}\}$
spanning the Krylov space, for instance the monomials
$\ket{b_k}\propto\widetilde H^k\ket{\Phi_0}$, the Chebyshev vectors
$\ket{b_k}\propto T_k(\widetilde H)\ket{\Phi_0}$, or the time-evolved states
$\ket{b_k}=U^k\ket{\Phi_0}$ of real-time QKD. The condition number
$\kappa(S_n)$ grows exponentially with $n$. For our small benchmark
systems $\kappa(S_n)$ reaches the inverse machine precision before, or at about, the number of iterations needed to reach $\varepsilon=10^{-6}$, see
Fig.~\ref{fig:conditioning}, Appendix~\ref{app:kappa}. The orthonormal
Krylov (Lanczos) vectors, obtained from this basis by a Gram-Schmidt
process, read $\ket{q_k}=\sum_{j\leq k}c_{kj}\ket{b_j}$, and
$\Lambda_k=\sum_{j\leq k}|c_{kj}|$ is the normalization of their preparation as
a linear combination of the $\ket{b_j}$. We show in
Appendix~\ref{app:kappa} that
\begin{equation}
    \frac{\max_{k\leq n}\Lambda_k^2}{n+1}\;\leq\;\kappa(S_n)\;\leq\;
    (n+1)\sum_{k\leq n}\Lambda_k^2 .
    \label{eq:kappa_lambda}
\end{equation}
Up to factors polynomial in $n$, the condition number of the overlap
matrix is the square of the largest normalization. Yet, preparing
orthonormal vectors does not remove the ill-conditioning of the Krylov
basis: it turns it into a number of repetitions, $\Lambda_n^2$ per
accepted sample, instead of a precision requirement on measured matrix
elements.

\section{Relation to quantum phase estimation}
\label{sec:qpe}

QPE~\cite{Kitaev1995,Cleve1998} with $\log_2 M$ phase qubits, implying $M$ powers of $U$, uses similar
ingredients to OQSD.
Although these methods produce different
outputs, they share interesting relationships.

In QPE, the outcome $j$ of a phase-register measurement leaves the
system register in the state
\begin{equation}
    \ket{\chi_j}\propto\sum_{k=0}^{M-1}e^{i\theta_jk}\,U^k\ket{\Phi_0},
    \qquad \theta_j=\frac{2\pi j}{M},
    \label{eq:qpe}
\end{equation}
which is a polynomial filter of $\ket{\Phi_0}$ whose modulus is maximal at
$z=e^{-i\theta_j}$,
with a characteristic width $\sim2\pi/M$ and
coefficients that do not depend on $\ket{\Phi_0}$~\cite{Cleve1998}.
OQSD instead measures
$m_n=\braket{q_n|U|q_n}$ to construct the Verblunsky
coefficients $a_n$, the matrix $h^{(n)}$, and its Ritz
values $z_j^{(n)}$ and vectors $v_j^{(n)}$.

Suppose that the so-called time-evolved states
$\ket{\Phi_k}=U^k\ket{\Phi_0}$,
whose overlaps are
$S_{kl}^{\ket{\Phi}}=
\braket{\Phi_k|\Phi_l}
=\braket{\Phi_0|U^{l-k}|\Phi_0}
=\mu_{l-k}$,
were orthonormal. Then all
$a_n$ vanish,
$\ket{q_k}=\ket{\Phi_k}$,
and $h^{(n)}$ reduces to its
subdiagonal: $U$ shifts $U^k\ket{\Phi_0}$ to
$U^{k+1}\ket{\Phi_0}$.
Truncating the recursion at order $M$ with the unitary truncation of
Sec.~\ref{sec:setting}, i.e.\ with a last coefficient of unit modulus,
here $a_{M-1}=1$, the truncated $h^{(M-1)}$ becomes the cyclic shift. Its
eigenvalues are $e^{-i\theta_j}$ for $j=0,\ldots,M-1$,
with $\theta_j$ defined as in Eq. (\ref{eq:qpe}),
thus corresponding to the QPE phase grid.
The eigenvectors of the truncated $h^{(M-1)}$ are
$v_j^{(M-1)}=f_j$,
where
\begin{equation}
(f_j)_k=e^{i\theta_jk}/\sqrt M
\label{eq:fourier}
\end{equation}
are normalized ``Fourier vectors''.
Their combinations define the Krylov states
$\ket{r_j^{(M-1)}}=
\sum_{k=0}^{M-1}(v_j^{(M-1)})_k\ket{q_k}$,
which coincide with the normalized QPE states
of Eq.~\eqref{eq:qpe} in the orthonormal limit.
Diagonalizing the cyclic shift thus amounts to
applying the discrete Fourier transform used in QPE
in this orthonormal setting.
The phase grid values and the
projected output states
of QPE can thus be related to the
Ritz values and Ritz
vectors of OQSD computed as if the time-evolved states were
orthonormal.

In the general OQSD case, the overlaps of the
time-evolved states
are encoded in the
coefficients $a_n$. OQSD uses them to
obtain Ritz values that approach the eigenvalues
of $U$ as the Krylov space converges,
instead of values on a grid of resolution $1/M$.
So, OQSD
can filter towards the lowest eigenvalue for $w_0\neq0$
but is non-unitary.
The price to pay is a post-selection overhead
$\Lambda_n^2$,
which itself grows when $w_0$ is small.
QPE instead uses the quantum Fourier transform and a
unitary circuit without requiring the time-evolved
states to be orthogonal. The price to pay is that the phase is sampled
on a grid of finite resolution $1/M$.
The ground state is
sampled with probability related to its weight $w_0$ in
$\ket{\Phi_0}$
and to the finite resolution of the grid
(which can substantially
lower the probability of a given phase outcome through the Dirichlet kernel~\cite{MessudSennane2026}).
The two methods thus exhibit different depth and sampling trade-offs:
QPE has a depth $\propto1/\varepsilon$ and a sampling overhead
$\propto w_0^{-1}$
for selecting the ground-state eigencomponent,
whereas OQSD has a depth
$\propto\log(1/\varepsilon)$
in the exponential-convergence regime
and a post-selection overhead $\Lambda_n^2$.

The relation between QPE and the Szeg\H{o} construction
can be extended beyond the case of orthonormal time-evolved
states, by considering the QPE probability of measuring
phase outcome $j$,
\begin{equation}
p_j^{\mathrm{QPE}}=
\left\|
\frac{1}{M}\sum_{k=0}^{M-1}
e^{i\theta_jk}U^k\ket{\Phi_0}
\right\|^2.
\label{eq:qpe_prob}
\end{equation}
It can be rewritten as
\begin{equation}
    p_j^{\mathrm{QPE}}=
    \frac{1}{M}f_j^\dagger S^{\ket{\Phi}}f_j,
    \label{eq:qpe_gram}
\end{equation}
where the OQSD time-evolved-state overlap matrix
$S_{kl}^{\ket{\Phi}}=\mu_{l-k}$, usually not
equal to $\delta_{kl}$, appears explicitly.
This highlights that the QPE probabilities depend on the same
spectral moments $\mu_{l-k}$ that determine the Szeg\H{o}
recursion, without assuming that the time-evolved states
are orthogonal.
The case of vanishing Verblunsky coefficients, for which
$S^{\ket{\Phi}}=I$ over the considered Krylov space, is recovered
as a special case
(Eq.~\eqref{eq:qpe_gram} then gives
$p_j^{\mathrm{QPE}}=1/M$,
i.e.\ a uniform phase-register distribution).

More explicitly, the spectral moments can be represented
exactly, for $|k|<M$, by $M$ phases $\vartheta_\ell$
and positive weights $\omega_\ell$ through
Szeg\H{o} quadrature~\cite{Jones1989,Gragg1993,Simon2005}:
\begin{equation}
\mu_k=\sum_{\ell=1}^{M}
\omega_\ell e^{-ik\vartheta_\ell},
\qquad |k|<M.
\label{eq:quadrature}
\end{equation}
The nodes $e^{-i\vartheta_\ell}$ are the eigenvalues of the unitary
truncation of $h^{(M-1)}$ (Sec.~\ref{sec:setting}), and $\omega_\ell$
is the weight of $\ket{\Phi_0}$ on the corresponding eigenvector.
Substituting this expression into
Eq.~\eqref{eq:qpe_gram} gives
\begin{equation}
p_j^{\mathrm{QPE}}=
\sum_{\ell=1}^{M}\omega_\ell
\left|
\frac1M\sum_{k=0}^{M-1}
e^{ik(\theta_j-\vartheta_\ell)}
\right|^2.
\label{eq:qpe_szego}
\end{equation}
Thus, the same spectral moments determine both the
Szeg\H{o} recursion ($M$ nodes and weights indexed by $\ell$) and the QPE probabilities ($M$ phase outcomes indexed by $j$).
The phases $\vartheta_\ell$ need not coincide with
the exact eigenphases of $U$: the equality concerns
the QPE probabilities, not an exact reconstruction
of the spectrum.

Finally, a relation between QPE and the Szeg\H{o} construction can also be established at the state fidelity level.
Let $w_0=|\braket{E_0|\Phi_0}|^2$.
For any polynomial $P$ of degree less than $M$ such that $\|P(U)\ket{\Phi_0}\|=1$,
the OQSD output state fidelity w.r.t. the exact ground-state is
$|\braket{E_0|P(U)|\Phi_0}|^2=w_0|P(z_0)|^2$, bounded by
\[
w_0|P(z_0)|^2
\leq F_M^{\mathrm{opt}}
= w_0\sum_{k=0}^{M-1}|Q_k(z_0)|^2
\leq1,
\]
where the first inequality follows from
the fact that the orthonormal polynomials $Q_0,\ldots,Q_{M-1}$
form a basis of polynomials of degree less than $M$ and the Cauchy--Schwarz inequality.
Now, for any QPE phase measurement outcome $j$,
the projected QPE output state fidelity w.r.t. the exact ground state satisfies
\[
|\braket{E_0|\chi_j}|^2
=\frac{w_0}{p_j^{\mathrm{QPE}}}
\left|\frac{1}{M}\sum_{k=0}^{M-1}
e^{i\theta_jk}z_0^k\right|^2
\leq F_M^{\mathrm{opt}}.
\]
This bounds the QPE output fidelity by the maximum
fidelity attainable in the same polynomial Krylov space, establishing some additional link between the two methods.

A relation between real-time Krylov methods and QPE was noted in
Ref.~\cite{Klymko2022}, where QPE and real-time Krylov diagonalization
are shown to be formally equivalent when the Toeplitz overlap matrix is
circulant, i.e.\ for commensurate eigenphases.
The properties of orthogonal polynomials
on the unit circle used here are standard~\cite{Simon2005}. To our
knowledge, their reading in terms of QPE has not been
made explicit.
We further demonstrated that the cyclic-shift construction above recovers the QPE
Fourier filters when the Verblunsky coefficients are
formally set to zero.
More generally, Eqs.~\eqref{eq:qpe_gram} and
\eqref{eq:qpe_szego} relate the QPE outcome distribution
to the spectral moments underlying the Szeg\H{o}
recursion, without requiring orthogonality of the
time-evolved states.
They concern the QPE outcome probabilities and output states, not an
equivalence between the quantum circuits or their costs.

\section{Ground-state preparation for QPE with Krylov methods}
\label{sec:prep}

The Ritz vector of the ground state can be used as the initial state of
QPE~\cite{Lee2026,OQKD2026}. In this section we first derive a bound
that holds for any polynomial filter, and then quantify the gain
obtained when OQSD prepares the initial state of QPE. Everything except
the cost of measuring the recursion coefficients applies to any Krylov
method that provides the Ritz polynomial.

QPE initialized from $\ket{\Phi_0}$ returns the ground state with
probability $w_0$, and therefore needs about $w_0^{-1}$ repetitions. One
may hope that a Krylov method, which prepares filtered states, avoids
this factor. It does not: post-selection can make the accepted states
purer, but it cannot make the ground state more frequent. Let
$z_0=e^{-i\tau x_0}$, with $x_0=(E_0-c)/\Omega$, be the eigenvalue of
$U$ for the ground state $\ket{E_0}$. A polynomial $P(U)$ multiplies
the ground-state component of $\ket{\Phi_0}$ by $P(z_0)$, so that the
weight of the ground state in $P(U)\ket{\Phi_0}$ is $w_0|P(z_0)|^2$.

\emph{Cost of OQSD.} Apply this to the Krylov vectors
$\ket{q_k}=Q_k(U)\ket{\Phi_0}$. The ground state has the weight
$w_0|Q_k(z_0)|^2$ on each of them, and since they are orthonormal these
weights add up to at most one:
\begin{equation}
    \sum_{k<D}|Q_k(z_0)|^2\leq\frac{1}{w_0},
    \label{eq:christoffel}
\end{equation}
with equality once the ground state lies in the Krylov space, i.e.\ at
convergence. The left-hand side is the inverse of the Christoffel
function at $z_0$~\cite{Simon2005}. The smaller $w_0$, the larger the
polynomials must be at $z_0$. The normalization $\Lambda_k=\sum_{j\leq k}|c_{kj}|$
bounds $|Q_k|$ on the whole circle, so a converged OQSD run has
$\sum_{k<D}\Lambda_k^2\gtrsim w_0^{-1}$ and, by Eq.~\eqref{eq:shots},
needs at least of order $1/(\sigma^2w_0)$ shots. The factor $w_0^{-1}$
of QPE is still there: OQSD pays it as post-selection rather than at the
readout of the phase register.

\emph{Any filtered state.} 
The same observation bounds any state
prepared by a polynomial filter, for instance a Ritz vector used as the
initial state of QPE. 
Let $\ket{r}=r(U)\ket{\Phi_0}$ be a normalized
state prepared by GQSP: the circuit applies $r(U)/\Lambda_r$ and
succeeds with probability $\Lambda_r^{-2}$. Its fidelity with the
ground state is $F=w_0|r(z_0)|^2$, and $|r(z_0)|\leq\Lambda_r$. Hence
\begin{equation}
    \frac{F}{\Lambda_r^2}\leq w_0 .
    \label{eq:fidelity_bound}
\end{equation}
The left-hand side is the probability that one run of the circuit is
accepted and yields the ground state, and the right-hand side is the
probability of finding the ground state directly in $\ket{\Phi_0}$. A
filter can remove the excited components, but it cannot enlarge the
ground-state amplitude $\sqrt{w_0}$: the accepted states can reach
$F\to1$, yet the fraction of all runs that yield the ground state stays
at most $w_0$. QPE preceded by a polynomial filter thus needs at least
as many attempts, $w_0^{-1}$, as QPE alone. What changes is where an
attempt fails: at the post-selection, at the end of a short circuit,
rather than at the readout of a full QPE circuit. The same ceiling
appears for filters implemented on a block
encoding~\cite{Lee2026,Park2026}.

\emph{Hybrid scheme.} The bound~\eqref{eq:fidelity_bound} fixes the
number of attempts, but not their cost. In QPE alone, each of the
$w_0^{-1}$ attempts is a full circuit of $M=2\pi\Omega/(\tau\varepsilon)$
calls to $U$ for an accuracy $\varepsilon$. A few OQSD iterations can
make most attempts fail on short circuits instead:
\begin{enumerate}
\item Run OQSD for a small number $n$ of iterations. The measured
coefficients $a_0,\dots,a_{n-1}$ give the truncated $h^{(n-1)}$, and its eigenvector $y$ for the
ground state gives the Ritz polynomial $r_n=\sum_{j=0}^{n-1}y_jQ_j$.
\item Prepare the Ritz vector $\ket{r_n}=r_n(U)\ket{\Phi_0}$ by GQSP. An
attempt costs about $n$ calls to $U$ and succeeds with probability
$\Lambda_{r_n}^{-2}$.
\item After each successful preparation, run QPE on $\ket{r_n}$. It
returns the ground state with probability $F_n$, the fidelity of
$\ket{r_n}$, instead of $w_0$.
\end{enumerate}
Obtaining the ground state once thus takes on average $1/F_n$ runs of
QPE and $\Lambda_{r_n}^2/F_n$ preparation attempts. To compare, we
define the number of calls to $U$ for QPE alone and for the hybrid
OQSD+QPE scheme,
\begin{equation}
    \begin{aligned}
    C_{\mathrm{QPE}}&=\frac{M}{w_0},\\
    C_{\mathrm{hyb}}(n)&=N_{\mathrm{rec}}(n)
    +\frac{(n+1)\Lambda_{r_n}^2}{F_n}+\frac{M}{F_n},
    \end{aligned}
    \label{eq:hybrid}
\end{equation}
where the three terms of $C_{\mathrm{hyb}}$ correspond to the three
steps. Note that certified bounds on the fidelity $F_n$ of the prepared
state, which sets the number of QPE runs, can be obtained from
Hamiltonian moments and bounds on the energy levels~\cite{LinIzmaylov2026}. For step~1 we take
$N_{\mathrm{rec}}(n)=\sum_{k<n}(k+1)\Lambda_k^2/\sigma_n^2$, with the
coefficients measured only to the precision
$\sigma_n=\varepsilon_n\tau/\Omega$ that matches the error
$\varepsilon_n$ of the Ritz value at depth $n$. The
bound in Eq.~\eqref{eq:fidelity_bound} still holds: the preparation attempts
are at least as many as the attempts of QPE alone,
$\Lambda_{r_n}^2/F_n\geq w_0^{-1}$. The gain is that each of them costs
$n$ calls instead of $M$. When the QPE runs dominate $C_{\mathrm{hyb}}$,
the gain $C_{\mathrm{QPE}}/C_{\mathrm{hyb}}$ approaches $F_n/w_0$, the
factor by which OQSD has raised the weight of the ground state. It is
at most $w_0^{-1}$, and the depth of the circuits remains that of QPE.

\begin{figure*}[t]
    \centering
    \includegraphics[width=\textwidth]{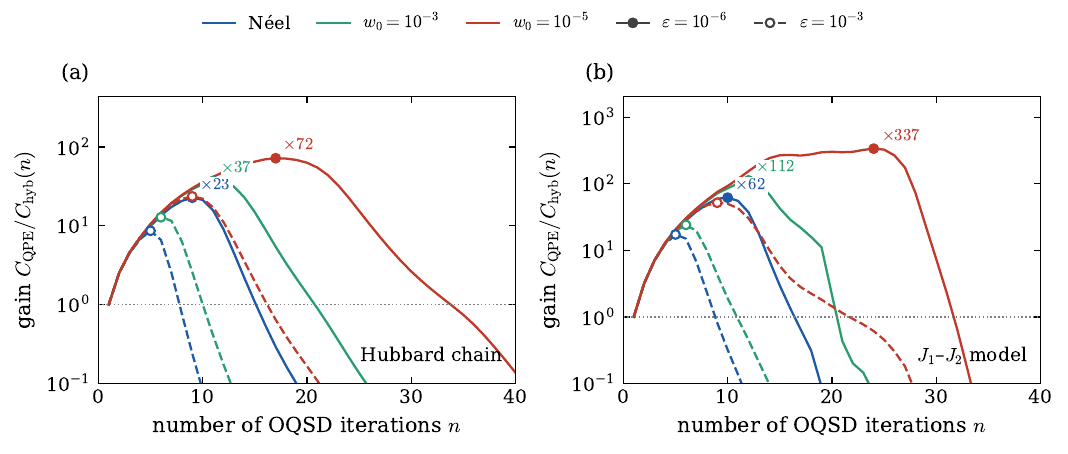}
    \caption{OQSD ($\eta=0.9$) as state preparation for QPE: gain
    $C_{\mathrm{QPE}}/C_{\mathrm{hyb}}(n)$ in total number of calls to
    $U$, Eq.~\eqref{eq:hybrid}, as a function of the number $n$ of OQSD
    iterations, for three initial weights (colors) and two target
    accuracies (solid: $\varepsilon=10^{-6}$, dashed:
    $\varepsilon=10^{-3}$). N\'eel: $w_0=8.2\times10^{-3}$ (Hubbard) and
    $4.0\times10^{-3}$ ($J_1$-$J_2$). Circles: optimal number of
    iterations, with the corresponding gain for $\varepsilon=10^{-6}$.
    Dotted: no gain. (a) Hubbard chain, (b) $J_1$-$J_2$ model.}
    \label{fig:hybrid}
\end{figure*}

\emph{Choice of the number of iterations.} More iterations raise $F_n$
and save QPE runs, but $N_{\mathrm{rec}}(n)$ and $\Lambda_{r_n}^2$ grow
exponentially with $n$. Fig.~\ref{fig:hybrid} shows the gain as a
function of $n$ on the benchmarks of Sec.~\ref{sec:numerics}, from the
N\'eel state and for smaller weights. It first grows with $n$, then
falls once the cost $N_{\mathrm{rec}}(n)$ of measuring the coefficients
dominates. A few iterations suffice: the Ritz value is still far from converged,
but the weight of the ground state has already grown by orders of
magnitude. On the $J_1$-$J_2$ model from the N\'eel state at
$\varepsilon=10^{-6}$, for instance, ten iterations raise it to
$F_n\approx0.3$: QPE is run a few times instead of a few hundred, and
the preparation attempts, on short circuits, cost much less than a
single QPE run. The gain grows when $w_0$ or $\varepsilon$ decreases.
Note that filters fixed in advance, such as the optimal polynomial
filter of Ref.~\cite{Lin2020b}, need an estimate of $E_0$ and of the
spectral gap $\Delta=E_1-E_0$ to set their position and width, and their degree grows as
the inverse of the gap. The Ritz polynomial $r_n$ needs neither: it is
fixed by the measured coefficients and adapts to the weights of the
eigenstates in $\ket{\Phi_0}$, at the price of the measurements counted
in $N_{\mathrm{rec}}(n)$.

\emph{Other Krylov methods.} Run to convergence, OQSD alone costs more
than QPE in total time, although its circuits are shorter by orders of
magnitude. The hybrid scheme uses it only where it is cheap,
in its first iterations, and leaves the final accuracy to QPE. Amplitude
amplification of the preparation would replace $\Lambda_{r_n}^2/F_n$ by
$\Lambda_{r_n}/\sqrt{F_n}\geq1/\sqrt{w_0}$, at the price of deeper
preparation circuits. The Ritz polynomial $r_n$ depends only on the
coefficients $a_k$, $k<n$, which can equally be obtained from measured
moments (Sec.~\ref{sec:comparison}). The scheme therefore applies to
real-time QKD as well, with a different cost $N_{\mathrm{rec}}$ and a
Ritz polynomial obtained from a regularized problem. This is the
approach of filtered QPE~\cite{Lee2026}, where Krylov filters built
from moments, with a penalty that trades overlap for success
probability, reduce the runtime of QPE by more than two orders of
magnitude on Fermi-Hubbard models. The gains of
Fig.~\ref{fig:hybrid} are of the same order. With OQSD, the
coefficients are measured on orthonormal states without threshold, and
the preparation of the initial state uses the same GQSP circuits as the
measurements.

\section{Results}
\label{sec:numerics}

\begin{figure*}[t]
    \centering
    \includegraphics[width=\textwidth]{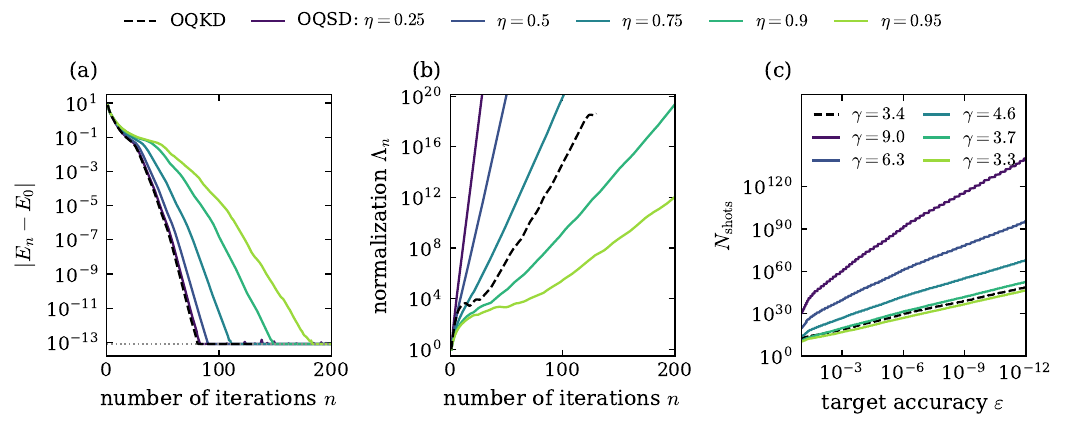}\\[2pt]
    \includegraphics[width=\textwidth]{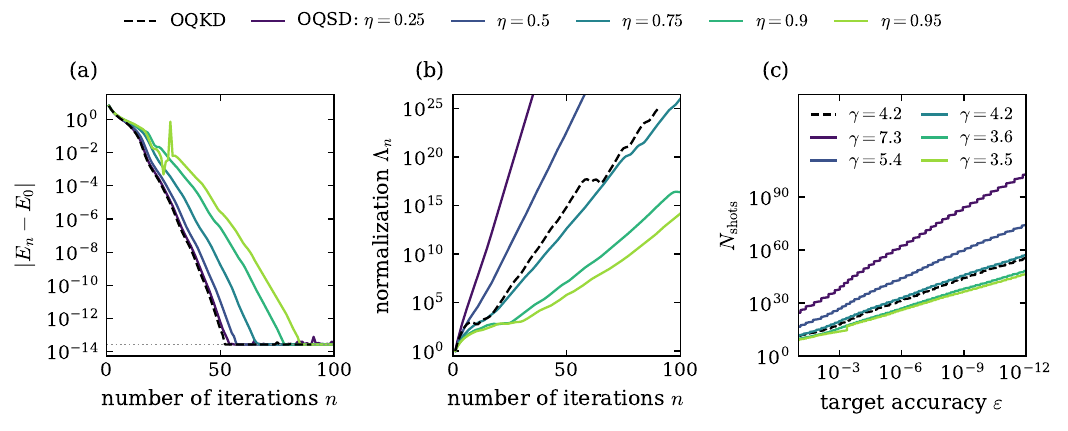}
    \caption{OQSD for several $\eta$, compared with OQKD (dashed), on the
    Hubbard chain (top) and on the $J_1$-$J_2$ model (bottom).
    (a) Ground-state energy error. (b) Normalization
    $\Lambda_n=\sum_{k\leq n}|c_{nk}|$. The vertical axis is cut at the largest
    value reached by OQKD. (c) Number of shots, Eq.~\eqref{eq:shots},
    and fitted exponent $\gamma$ of $N_{\mathrm{shots}}\propto\varepsilon^{-\gamma}$.}
    \label{fig:unitary}
\end{figure*}

We consider two benchmarks, both started from the N\'eel state. The
first is the one-dimensional Hubbard chain
\begin{equation}
    H=-t\sum_{i,s}\big(c^\dagger_{is}c_{i+1,s}+\mathrm{h.c.}\big)
    +U_{\mathrm H}\sum_in_{i\uparrow}n_{i\downarrow},
    \label{eq:hubbard}
\end{equation}
where $c^\dagger_{is}$ creates an electron of spin $s$ on site $i$ and
$n_{is}=c^\dagger_{is}c_{is}$, with $N=14$ sites, open boundaries,
hopping $t=1$ and on-site interaction $U_{\mathrm H}=4$, at half filling
and zero magnetization (dimension $1.2\times10^{7}$). The ground-state
weight of the N\'eel state is $w_0=8.2\times10^{-3}$, below the value
$0.1$ taken as sufficient in the analysis of thresholded Krylov methods
of Ref.~\cite{Epperly2022}, and the relative spectral gap is
$(E_1-E_0)/(E_{\max}-E_0)=0.0046$. The second benchmark is the
frustrated Heisenberg model of Ref.~\cite{OQKD2026},
\begin{equation}
    H=J_1\sum_{\langle i,j\rangle}\mathbf S_i\cdot\mathbf S_j
    +J_2\sum_{\langle\langle i,j\rangle\rangle}\mathbf S_i\cdot\mathbf S_j ,
    \label{eq:j1j2}
\end{equation}
where $\mathbf S_i$ is the spin-$1/2$ operator of site $i$ and the sums
run over nearest and next-nearest neighbors, on a periodic $4\times6$
square lattice with $J_1=1$ and $J_2=0.5$, in the sector $S_z=0$
(dimension $2.7\times10^{6}$), with $w_0=4.0\times10^{-3}$ and a
relative spectral gap of $0.021$. Note that the N\'eel state is not an
eigenstate of the total spin $\mathbf S^2$: the first excited level
with a weight in $\ket{\Phi_0}$ is not restricted to the spin sector of
the ground state. Starting from a state of definite total spin would
remove the other sectors from the spectral measure and may speed up the
convergence of all Krylov methods.

We compare OQSD with two references, along two axes. OQKD uses the same
orthogonal construction with another access to the Hamiltonian
(Sec.~\ref{sec:recursion_alone}), whereas real-time QKD uses the same
propagator with another treatment of the ill-conditioning
(Sec.~\ref{sec:comparison}). The first reference is OQKD~\cite{OQKD2026},
the exact Lanczos recursion on $\widetilde H$ with an ideal block
encoding (Sec.~\ref{sec:recursion_alone}). The second is real-time QKD,
i.e.\ thresholded Krylov diagonalization from the moments of the same
propagator (Sec.~\ref{sec:comparison}). In all methods, the
Hamiltonian is rescaled as in Sec.~\ref{sec:setting} with a window set by
the exact extremal eigenvalues: $c$ is the center of the spectrum and
$\Omega$ exceeds its half-width by $0.5\%$, so that the spectrum
occupies a fraction $\eta/1.005$ of the circle for OQSD. OQSD can
estimate this window itself, see below, whereas a block encoding reaches it only
by spectral amplification, see Appendix~\ref{app:cost}. Gates are exact,
$U$ is applied without Trotter error, and expectation values are exact
unless stated otherwise.

\subsection{OQSD versus OQKD}
\label{sec:recursion_alone}

\paragraph*{Filling fraction and spectral window.}
Fig.~\ref{fig:unitary} shows a trade-off controlled by $\eta$. For
small $\eta$ the arc occupied by the spectrum is short and looks
locally like an interval: the convergence is close to that of OQKD, but
$Q_n$, small on the arc, grows on the long empty arc, and $\Lambda_n$
grows much faster than for OQKD. For $\eta\to1$ the empty arc shrinks
and $\Lambda_n$ grows more slowly than for OQKD. However, the ground
state and the highest level, at the two ends of the arc, then become
close on the circle across the short empty arc, which slows down the
convergence: at $\eta=0.9$ and $0.95$ OQSD needs up to about twice as
many iterations as OQKD. In the noiseless cost model of
Eq.~\eqref{eq:shots}, $N_{\mathrm{shots}}$ nevertheless decreases with
$\eta$, and falls below that of OQKD at $\eta=0.95$ on the Hubbard chain
and already at $\eta=0.9$ on the $J_1$-$J_2$ model
[Fig.~\ref{fig:unitary}(c)]. The filling fraction thus sets a trade-off
between the number of iterations and the number of shots.

A filling close to one requires a window close to the spectrum. A
window too wide wastes part of the circle: with
$\Omega_s=(E_{\max}-E_0)/2$ the half-width of the spectrum, the spectrum
only fills the fraction $\eta\,\Omega_s/\Omega$. The window given by the
1-norm of the Pauli decomposition is two to four times too wide, so that
a nominal $\eta=0.95$ falls to $0.5$ or below, at a cost of many orders
of magnitude in shots, and OQKD suffers equally from a loose
normalization of its block encoding. A window too narrow is worse: if
it misses more than a fraction $1-\eta$ of the spectrum, the top of the
spectrum wraps around the circle next to the ground state, and the
readout returns a wrong level. Since the spectral width is not known in
advance, OQSD is first run with the loose window, which always contains
the spectrum. Its two extreme Ritz values approach the edges from
inside, and about twenty iterations give the width to $1\%$, enough for
$\eta=0.99$. OQSD is then restarted with the estimated window, slightly
enlarged, see Appendix~\ref{app:window}. The convergence and the readout
of OQSD at $\eta=0.99$ are discussed in Appendix~\ref{app:eta_one}.

\paragraph*{Measurement cost.}
The exponent $\gamma$ of $N_{\mathrm{shots}}\propto\varepsilon^{-\gamma}$
[Fig.~\ref{fig:unitary}(c) and Fig.~\ref{fig:gamma} of
Appendix~\ref{app:figs}] decreases with $\eta$ and, for $\eta\gtrsim0.9$,
becomes comparable to that of OQKD. It follows from two rates. We write
$\Lambda_n\propto e^{\nu n}$ for the growth of the normalization and
$|E_n-E_0|\propto e^{-r_cn}$ for the convergence, which is exponential
as for Krylov approaches~\cite{Saad1980}. The number of iterations
needed is then $D_\varepsilon\simeq\ln(1/\varepsilon)/r_c$, which is
the origin of the logarithmic depth, and the sum in
Eq.~\eqref{eq:shots} is dominated by its last term,
$\Lambda_{D_\varepsilon}^2\propto\varepsilon^{-2\nu/r_c}$. With
$\sigma\propto\varepsilon$,
\begin{equation}
    \gamma\simeq2+\frac{2\nu}{r_c} .
    \label{eq:gamma}
\end{equation}
The first term comes from the statistical cost $1/\sigma^2$, and the
second from the growth of $\Lambda_n^2$ over the $D_\varepsilon$
iterations. The rates fitted on the convergence curves reproduce the
fitted exponents closely. Increasing $\eta$ lowers both rates, $\nu$
faster than $r_c$. The rate $\nu$ is set mainly by the filling
fraction, whereas $r_c$ decreases when the gap closes, so that $\gamma$
is expected to grow with system size.

\paragraph*{Statistical noise.}
The cost model of Eq.~\eqref{eq:shots} assumes that a precision $\sigma$
on the measured quantities gives the accuracy
$\varepsilon=\delta E_\sigma$ on the energy, where
$\delta E_\sigma=\Omega\sigma$ for OQKD and $\Omega\sigma/\tau$ for OQSD
is the noise expressed in energy units. We test this assumption by
adding an independent Gaussian error at every iteration, of standard
deviation $\sigma$ on $\braket{\widetilde H}_n$ and on
$\braket{\widetilde H^2}_n$ for OQKD, and $\sigma/\sqrt2$ on the real
and imaginary parts of $m_n$ for OQSD, see Fig.~\ref{fig:noise},
Appendix~\ref{app:figs}. The next polynomial is built from the noisy
coefficients. No threshold is applied to the coefficients: a run is
stopped only when the noisy data are inconsistent, i.e.\ $|a_n|\geq1$
for OQSD or $\beta_{n+1}^2\leq0$ for OQKD. Both methods converge until the error reaches a plateau,
nearly proportional to the noise [Fig.~\ref{fig:noise}(c)]. For OQSD at
$\eta=0.9$, the plateau is about the noise in energy units, as the cost
model assumes, and it fluctuates more from one realization to the next:
errors on $a_n$ propagate through the recursion~\eqref{eq:szego} and
through the division in $a_n=-\overline{m_n}/\overline{a_{n-1}}$, and
at the largest noise OQSD no longer converges. For OQKD, the plateau is
ten to twenty times lower: at equal energy accuracy, OQKD tolerates a
noise ten to twenty times larger than the cost model assumes, so that
the model underestimates the number of shots of OQSD relative to OQKD. Correcting the cost model by the measured plateaus,
OQSD at $\eta=0.9$ remains cheaper than OQKD on the $J_1$-$J_2$ model,
except at the lowest accuracies, where the two become comparable. On the
Hubbard chain, where it was already more expensive, the difference
grows.

\paragraph*{Dependence on the initial weight.}
To control $w_0$, we use the family of initial states
$\ket{\Phi_0(w_0)}=\sqrt{w_0}\ket{E_0}+\sqrt{1-w_0}\ket{R}$, where
$\ket{R}$ is the normalized component of the N\'eel state orthogonal to
the ground state. The weights of the N\'eel state and of a random
state are marked on the figures. A smaller weight costs only about
$\ln(1/w_0)/r_c$ additional iterations, over which $\Lambda_n$ grows by a
factor $w_0^{-\nu/r_c}$. The normalization at the number of iterations
that reaches $\varepsilon=10^{-6}$ therefore follows a power law,
$\Lambda_{D_\varepsilon}\propto w_0^{-s}$ with $s\simeq\nu/r_c$, over
twenty decades of weight, see Fig.~\ref{fig:w0}, Appendix~\ref{app:figs},
at $\eta=0.9$. The number of shots, dominated by
$\Lambda_{D_\varepsilon}^2$, scales as $w_0^{-2s}$:
more steeply than the floor $1/(\sigma^2w_0)$ of
Eq.~\eqref{eq:christoffel}, but less than the $w_0^{-2}$ of statistical
phase estimation~\cite{Oumarou2026}. At $\eta=0.99$ the exponent comes close to that of this floor, see Fig.~\ref{fig:shots}. These costs assume the ideal
stopping point $D_\varepsilon$: at small weight the Ritz value first
stays on a plateau at $E_1$, where a criterion based on its stability
would stop, for OQSD as for any Krylov method.

\subsection{OQSD versus real-time QKD}
\label{sec:comparison}

\begin{figure*}[t]
    \centering
    \includegraphics[width=\textwidth]{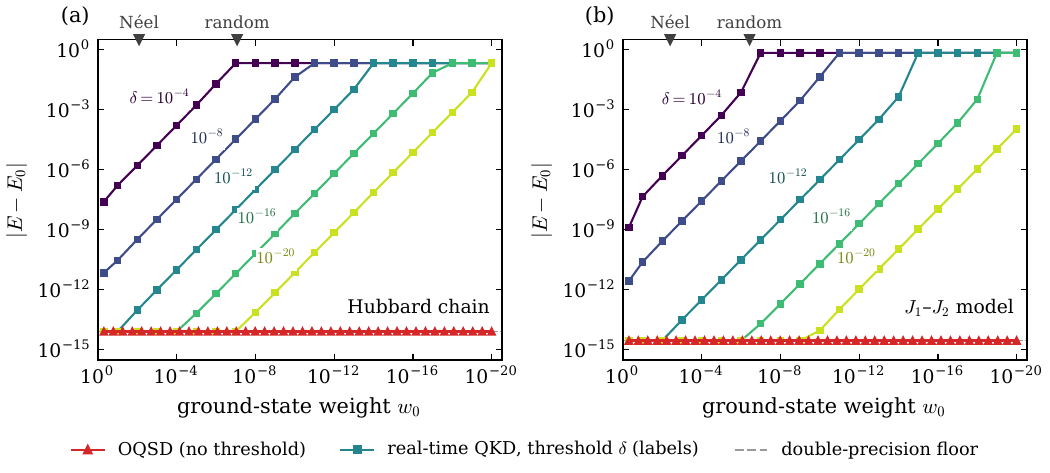}
    \caption{Real-time QKD from exact moments of $U$
    ($\eta=0.9$) at fixed threshold $\delta$ (labels, every other
    threshold of the set $10^{-4},10^{-6},\dots,10^{-20}$), compared with
    OQSD, which has no threshold, as a function of the
    ground-state weight $w_0$ of $\ket{\Phi_0(w_0)}$, without statistical
    noise. Moments: smallest error over the dimensions
    $D\in\{160,220,280,340\}$ (a) and $\{120,160,200,250\}$ (b), in
    double precision for $\delta\geq10^{-8}$ and in extended precision
    below. OQSD: smallest error over the number of iterations, in double precision.
    Among the eigenvalues of the thresholded problem, those beyond the
    middle of the empty arc are discarded.
    Dashed: double-precision floor. Triangles: as in
    Fig.~\ref{fig:w0}. (a) Hubbard chain, (b) $J_1$-$J_2$ model.}
    \label{fig:threshold}
\end{figure*}

\begin{figure*}[t]
    \centering
    \includegraphics[width=\textwidth]{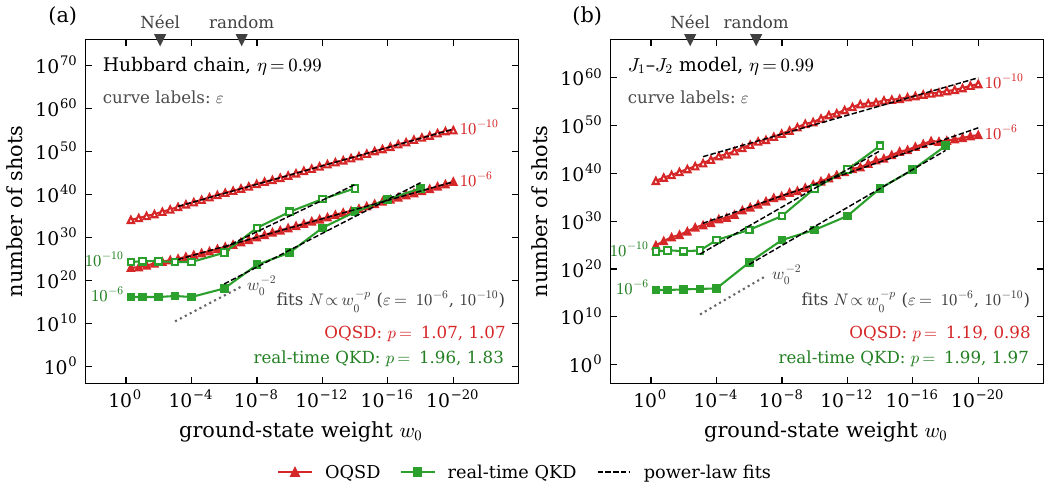}
    \caption{Number of shots needed to reach an accuracy $\varepsilon$
    (labels) as a function of the ground-state weight $w_0$, from
    noiseless data at $\eta=0.99$: Eq.~\eqref{eq:shots} with
    $\sigma=\varepsilon\tau/\Omega$ for OQSD, its
    energy read with one node of the unitary truncation fixed at $z=-1$, see Appendix~\ref{app:eta_one}, and Eq.~\eqref{eq:shots_moments} with
    $f=100$ for real-time QKD, $\delta^*$ being interpolated between
    the nine thresholds $10^{-4},10^{-6},\dots,10^{-20}$ (double precision
    down to $10^{-10}$, extended precision below, at
    $w_0=10^{-4},10^{-6},\dots,10^{-20}$), with
    $D\in\{280,385,490,595\}$ (a) and $\{160,215,270,340\}$ (b). Filled symbols: $\varepsilon=10^{-6}$, open symbols:
    $\varepsilon=10^{-10}$. The curves of real-time QKD end at the
    smallest weight that a threshold $\delta\geq10^{-20}$ resolves. Dashed: power-law fits
    $N_{\mathrm{shots}}\propto w_0^{-p}$, for $w_0\leq10^{-3}$
    (OQSD) and for the weights at which the threshold condition
    sets $\sigma$ (real-time QKD). The exponents $p$ are given in the
    panels for the two accuracies. Dotted: slope $w_0^{-2}$, which follows from
    $\sigma\propto\varepsilon w_0$ (see text). Triangles: as in Fig.~\ref{fig:w0}.
    (a) Hubbard chain, (b) $J_1$-$J_2$ model.}
    \label{fig:shots}
\end{figure*}

Real-time QKD uses the same propagator as OQSD. It performs Krylov diagonalization from the moments
$\mu_k=\braket{\Phi_0|U^k|\Phi_0}$, $k\leq D$, with the same propagator
($\eta=0.9$, and $\eta=0.99$ for the number of shots) and window. The moments give the overlap matrix
$S_{jk}=\mu_{k-j}$ of the states $U^k\ket{\Phi_0}$ and the matrix of $U$
between them, $M_{jk}=\mu_{k-j+1}$. The eigenvalues of $S$ below a
threshold $\delta$ are discarded~\cite{Epperly2022}, and the energy is
read from the generalized eigenvalue problem $Mv=zSv$ as in
Eq.~\eqref{eq:readout}. Larger time steps improve the conditioning of
real-time QKD, and the aliasing of the energies that appears for
$\eta>1$ can be undone classically~\cite{JainMaitra2026}. We keep $\eta<1$ for
both methods.

Without noise and without threshold, the two methods are the same
calculation: the vectors $\ket{q_n}$, $n<D$, span the same space as the
states $U^k\ket{\Phi_0}$, $k<D$, and the generalized eigenvalue problem
is the diagonalization of the truncated matrix $h^{(D-1)}$ written in a
non-orthogonal basis. They differ only in how the conditioning of this
space is handled. OQSD orthonormalizes explicitly, one vector at a time,
and never forms $S$. Real-time QKD must regularize $S$,
whose condition number exceeds the inverse of any realistic precision
on the moments well before convergence (Fig.~\ref{fig:conditioning}).
The threshold is thus the one parameter that distinguishes the two
methods, and we isolate its effect by comparing them without statistical
noise: the moments are exact, and $\delta$ is varied from $10^{-4}$ to
$10^{-20}$, the smallest thresholds being treated in extended-precision
arithmetic so that rounding errors do not act as noise on the moments.
The initial states are the $\ket{\Phi_0(w_0)}$ defined above, with $w_0$
from $0.5$ to $10^{-20}$. We proceed in three steps: the error that a
given threshold allows, the depth, and the number of shots that these
noiseless data imply.

\paragraph*{Error at fixed threshold.}
At fixed threshold, the error of real-time QKD is set by the ratio
$\delta/w_0$. Fig.~\ref{fig:threshold} shows its smallest error over
dimensions up to several times the number of iterations of OQSD, as a function
of $w_0$. It follows
\begin{equation}
    |E-E_0|\simeq C\,\frac{\delta}{w_0}
    \label{eq:threshold_law}
\end{equation}
over the whole range and for all thresholds, with a prefactor $C\ll1$
that depends on the model and on the threshold. The reason is that the ground state contributes to the overlap
matrix $S$ a direction of eigenvalue of order $w_0D$: as $w_0$ decreases at fixed
$\delta$, this direction is resolved less and less accurately. Once
$w_0\lesssim10^{-3}\delta$ it falls below the threshold and is
discarded, and the method returns the first excited level. This is the
resolvability condition identified for Chebyshev-based Krylov
diagonalization in Ref.~\cite{Park2026}: the ground-state signal in the
moments must exceed the noise floor of the thresholded problem (plateaus of
Fig.~\ref{fig:threshold}). The thresholded estimate is moreover not
variational and oscillates with $D$. The threshold cannot be lowered
below the precision at which the moments are known. Reaching
$\varepsilon=10^{-6}$ at $w_0=10^{-10}$ already requires moments known
to $10^{-13}$ or better, i.e.\ at least $10^{26}$ shots per moment. The
classical diagonalization can be carried out in extended precision, as
done here, but on a device coherent errors (Trotter bias,
miscalibration), which do not average out with the number of shots, set
a floor on $\delta$ long before, and hence, by
Eq.~\eqref{eq:threshold_law}, a smallest weight of order
$C\delta/\varepsilon$. OQSD has no threshold and no such floor: it
reaches the double-precision floor at all weights down to $10^{-20}$,
within a few hundred iterations. Since $w_0$ decreases exponentially with
system size, this floor questions the scalability of real-time QKD.

\begin{table}[t]
\caption{Depth (largest number of calls to $U$ in one circuit) needed to
reach $\varepsilon=10^{-6}$ without noise at $\eta=0.9$, for OQSD and for real-time
QKD at three thresholds $\delta$, as a function of
the ground-state weight $w_0$. For real-time QKD, whose error
oscillates with $D$: first of three consecutive dimensions with an
error below $\varepsilon$ (double precision, the column
$\delta=10^{-14}$ was checked in extended precision). Dash: not reached
within $D=400$ (Hubbard) or $260$ ($J_1$-$J_2$).}
\label{tab:moments}
\begin{ruledtabular}
\begin{tabular}{llcccc}
 & & & \multicolumn{3}{c}{moments, $\delta=$} \\
 & $w_0$ & OQSD & $10^{-6}$ & $10^{-10}$ & $10^{-14}$ \\
\hline
Hubbard      & $6\times10^{-3}$    & 96  & 225 & 143 & 110 \\
             & $7\times10^{-5}$    & 110 & 325 & 193 & 142 \\
             & $10^{-8}$           & 140 & -- & 377 & 244 \\
             & $1.5\times10^{-12}$ & 173 & -- & -- & -- \\
$J_1$-$J_2$ & $6\times10^{-3}$    & 46  & 103 & 59  & 46  \\
             & $7\times10^{-5}$    & 56  & 134 & 87  & 62  \\
             & $10^{-8}$           & 71  & -- & 158 & 112 \\
             & $1.5\times10^{-12}$ & 85  & -- & -- & -- \\
\end{tabular}
\end{ruledtabular}
\end{table}

\paragraph*{Depth.}
Thresholding slows the convergence, and real-time QKD compensates by a
larger dimension, i.e.\ deeper circuits (Table~\ref{tab:moments}). Close
to the weight of the N\'eel state, it needs from about the depth of
OQSD, at the smallest threshold,
to more than twice that depth at the largest. The difference grows as
$w_0$ decreases, and the larger thresholds no longer reach the target. Between the depth of OQSD and that of real-time QKD lies a band of
depths where only OQSD converges, which widens as $w_0$ decreases.

\paragraph*{From the threshold to a number of shots.}
The data above are noiseless. To compare sampling costs, we apply to
both methods the assumption of Eq.~\eqref{eq:shots}: a measured quantity
known to a precision $\sigma$ costs $1/\sigma^2$ shots. For OQSD nothing
changes: $\sigma=\varepsilon\tau/\Omega$ and the cost is
that of Eq.~\eqref{eq:shots}, as supported at $\eta=0.9$ by the simulations with
noise of Sec.~\ref{sec:recursion_alone}. For real-time QKD, the $D$ moments are measured to a
precision $\sigma$ that must satisfy two conditions.

(i) \emph{Accuracy.} As for OQSD, the noise must not exceed the
target in energy units, $\sigma\leq\varepsilon\tau/\Omega$.

(ii) \emph{Threshold.} The noise on $S$ must stay below the threshold,
$\sigma\leq\delta/f$ with a safety factor $f$, or it produces spurious
eigenvalues. The threshold itself must be small enough to reach
$\varepsilon$ at the weight considered. We call
$\delta^*(\varepsilon,w_0)$ the largest threshold that does, read from
the data of Fig.~\ref{fig:threshold}. By Eq.~\eqref{eq:threshold_law},
$\delta^*\simeq\varepsilon w_0/C$.

The cost of real-time QKD is then
\begin{equation}
    N_{\mathrm{shots}}^{\mathrm{mom}}=\frac{D}{\sigma^2},\qquad
    \sigma=\min\!\Big(\frac{\varepsilon\tau}{\Omega},\frac{\delta^*}{f}\Big),
    \label{eq:shots_moments}
\end{equation}
with $D$ the dimension at which the threshold $\delta^*$ reaches
$\varepsilon$. We take $f=100$, on the basis of simulations with
Gaussian noise on the moments at large weight: with the common choice
$f=10$, and still with $f=30$, a sizable fraction
of the realizations fail, mostly at the largest dimensions, with an
error far above the noise in energy units, whereas with $f=100$ none
does. When condition (ii) sets $\sigma$,
$N_{\mathrm{shots}}^{\mathrm{mom}}$ scales as $f^2$.

\paragraph*{Number of shots.}
Fig.~\ref{fig:shots} is drawn at $\eta=0.99$, which minimizes the
number of shots of OQSD on the Hubbard chain, see
Appendix~\ref{app:eta_one}. The energy of OQSD
is read with one node of the unitary truncation fixed at $z=-1$, which
never falls below $E_0$, so that the first depth below $\varepsilon$
cannot be a crossing of $E_0$. Real-time QKD depends little on $\eta$:
at large weight its cost is the same at $\eta=0.9$ and $0.99$. In this
model real-time QKD is cheaper at almost all weights where it converges,
and the two conditions give two regimes.

At large weight, condition (i) sets $\sigma$: the threshold that
reaches $\varepsilon$ is above the statistical precision that the
accuracy requires anyway, so thresholding costs nothing and
$N_{\mathrm{shots}}^{\mathrm{mom}}$ does not depend on $w_0$ (plateaus
of the real-time QKD curves in Fig.~\ref{fig:shots}). In this regime
real-time QKD needs many orders of magnitude fewer shots than OQSD. The two approaches use the same Krylov space and pay its
conditioning in different ways. By Eq.~\eqref{eq:kappa_lambda},
resolving the whole space of dimension $D_\varepsilon$ costs of order
$\kappa(S_{D_\varepsilon})$ repetitions per unit precision, whether it
is paid as the post-selection overhead $\Lambda_n^2$ or by resolving the
smallest eigenvalue of $S$. The thresholded method does not need the
whole space: it discards the ill-conditioned directions, which
contribute little to the ground-state energy, and compensates the slower
convergence by a larger dimension. OQSD cannot, because the
$n$-th vector is prepared with its full normalization $\Lambda_n$,
however small its contribution to the energy.

At small $w_0$, condition (ii) takes over: the threshold must follow
$w_0$, hence $\sigma\propto\varepsilon w_0$ and
$N_{\mathrm{shots}}^{\mathrm{mom}}\propto\varepsilon^{-2}w_0^{-2}$. The
error bound of Ref.~\cite{Kirby2024}, linear in the noise with a
prefactor $w_0^{-1}$, gives the same scaling. The fitted exponents $p$ of
$N_{\mathrm{shots}}\propto w_0^{-p}$ (Fig.~\ref{fig:shots}) are close
to $2$. For OQSD, $p$ is close to one: the number of shots grows as the
floor $1/(\sigma^2w_0)$ of Eq.~\eqref{eq:christoffel}, the same
dependence on $w_0$ as QPE, although it remains many orders of magnitude
above this floor. The value $p=0.98$ obtained on the $J_1$-$J_2$ model
at $\varepsilon=10^{-10}$ does not contradict Eq.~\eqref{eq:christoffel},
which bounds the number of shots itself and imposes $p\geq1$ only
asymptotically. OQSD tolerates a noise independent of $w_0$, and its
exponents are smaller than those of real-time QKD by about one, so that the difference between the
two methods decreases with $w_0$. At $\varepsilon=10^{-6}$ the two costs
become comparable at the smallest weight that a threshold
$\delta\geq10^{-20}$ still resolves (end of the curves in
Fig.~\ref{fig:shots}).

\section{Discussion and conclusion}
\label{sec:discussion}

\begin{table*}[t]
\caption{Comparison of the three methods on our benchmarks, without
hardware noise. $\varepsilon$: target accuracy on the energy,
$\gamma$: exponent of $N_{\mathrm{shots}}\propto\varepsilon^{-\gamma}$,
$\nu$ and $r_c$: growth rate of $\Lambda_n$ and convergence rate,
$\delta$: threshold of real-time QKD.}
\label{tab:summary}
\begin{ruledtabular}
\begin{tabular}{p{3.6cm}p{4.2cm}p{4.2cm}p{4.6cm}}
 & OQKD & OQSD & real-time QKD \\
\hline
Access to $H$ & block encoding (walk) & controlled propagator & controlled
propagator \\
Measured per iteration & $\braket{\widetilde H}_n$, $\braket{\widetilde H^2}_n$ on $\ket{q_n}$ & $m_n$ on $\ket{q_n}$ & moments $\mu_k$ on $\ket{\Phi_0}$ \\
Regularization & none & none & threshold $\delta$ \\
Iterations (depth) for $\varepsilon$ & smallest & up to about twice OQKD &
from OQSD to more than twice OQSD \\
Shots versus $\varepsilon$ & $\varepsilon^{-\gamma}$, $\gamma>2$ &
$\varepsilon^{-\gamma}$, $\gamma\simeq2+2\nu/r_c$, comparable to OQKD for $\eta\gtrsim0.9$ &
$\varepsilon^{-2}$ at large $w_0$, $\varepsilon^{-2}w_0^{-2}$ at small $w_0$ \\
Shots relative to OQSD & comparable for $\eta\gtrsim0.9$ & reference &
many orders of magnitude fewer at large $w_0$, comparable at the smallest
$w_0$ resolved by $\delta$ \\
Shots versus $w_0$ & power law & $w_0^{-2s}$, $s\simeq\nu/r_c$ ($\eta=0.9$), close to $w_0^{-1}$ at $\eta=0.99$ &
independent of $w_0$ at large $w_0$, then $\propto w_0^{-2}$ \\
Noise on the energy & plateau ten to twenty times below the noise &
plateau at the noise & moments known to a precision $\propto w_0$ \\
Smallest weight & no threshold floor & no floor (tested to $10^{-20}$) &
$w_0\gtrsim10^{-3}\delta$ \\
\end{tabular}
\end{ruledtabular}
\end{table*}

Table~\ref{tab:summary} summarizes the three methods. OQSD runs the
orthogonal Lanczos construction of OQKD with the propagator as the only
quantum operation, through the Szeg\H{o} recursion for orthogonal
polynomials on the unit circle: the $n$-th Krylov vector is a polynomial
of degree $n$ in $U$, prepared by GQSP, and one complex expectation value
per iteration fixes the next one. 
QPE can be related
to an OQSD recursion evaluated as if the time-evolved
states were orthonormal, and its outcome probabilities depend on the
same spectral moments as the Szeg\H{o} recursion
(Sec.~\ref{sec:qpe}),
while
the two methods
exhibit different
depth versus sampling trade-offs.
Heisenberg-limited early fault-tolerant algorithms~\cite{Lin2022,Ding2023}
reach a total evolution time $\propto\varepsilon^{-1}$ with depths that
grow as an inverse power of $\varepsilon$. OQKD and OQSD occupy the
opposite corner, with a depth that grows only as $\log(1/\varepsilon)$
and a number of shots $\propto\varepsilon^{-\gamma}$, $\gamma>2$
(Fig.~\ref{fig:gamma}). For OQSD, $\gamma$ decreases as the filling fraction $\eta$
increases, up to $\eta\approx0.95$ on the $J_1$-$J_2$ model, and becomes
comparable to that of OQKD for $\eta\gtrsim0.9$.
Real-time QKD lies in between, and its comparison
with statistical phase estimation is given in Ref.~\cite{Oumarou2026}.

\paragraph*{When to prefer OQSD.}
Compared with OQKD, OQSD needs up to about twice as many iterations but,
at $\eta\gtrsim0.9$, a comparable or smaller number of shots in the
noiseless cost model, and OQKD tolerates more statistical noise. OQKD is
therefore preferable when a block encoding with a normalization close to
the spectral width is available, and OQSD when only time evolution is
available. In both cases a small weight is paid through a normalization
that grows as a power of $w_0^{-1}$, and the bound~\eqref{eq:christoffel}
keeps the sampling cost above $w_0^{-1}$, that of QPE. The same
comparison holds between OQKD and thresholded Krylov diagonalization from
Chebyshev moments of the walk~\cite{Kirby2023}.
These comparisons count calls, and a call to $U$ and a call to the walk
of OQKD do not cost the same, see Appendix~\ref{app:cost}. OQSD and
real-time QKD call the same $U$, so their comparison in calls is also a
comparison in gates.

Compared with real-time QKD, which uses the same propagator, the two
methods are the same calculation without noise and without threshold:
the coefficients $a_n$ are functions of the moments $\mu_k$ alone, through
the Levinson algorithm~\cite{Levinson1946,Simon2005}, which is
essentially the quantum Szeg\H{o} quadrature construction~\cite{Kirby2025}.
Explicit orthonormalization pays for the whole conditioning of the
Krylov basis, whereas thresholding pays only for the directions it keeps.
With free circuit depth and a threshold that can follow $w_0$, real-time
QKD therefore obtains the energy with far fewer shots. The two methods
are thus complementary, and OQSD is the method of choice in two
situations. (i) \emph{Limited depth.} Below the
smallest depth of real-time QKD, only OQSD reaches the target, and this
band widens as $w_0$ decreases (Table~\ref{tab:moments}). In early
fault-tolerant devices the depth of a circuit, rather than the number of
its repetitions, is often the binding constraint~\cite{Lin2022,Ding2023}.
Both methods count calls to controlled-$U$. A controlled call costs about
as much as an evolution of duration $\tau/2$, see Appendix~\ref{app:gqsp},
and for some Hamiltonians a
symmetry removes the control qubit of real-time
QKD~\cite{Mariella2026,Cobos2026,Byrne2025}, but neither changes the
difference in depth (our benchmarks, as set up here, do not have this
symmetry). Hardware noise does not reverse the ranking
either: with an error rate $p_{\mathrm{err}}$ per call to $U$, the
$\Delta D$ additional calls of real-time QKD cost it a factor of about
$e^{2p_{\mathrm{err}}\Delta D}$ in shots, and cancelling an advantage of
ten orders of magnitude with $\Delta D\approx100$ would require
$p_{\mathrm{err}}\approx0.1$, a regime in which neither method works.
(ii) \emph{Small ground-state weight.} Real-time QKD works only as long as
$w_0\gtrsim10^{-3}\delta$, and its threshold must stay above the
precision at which the moments are known, set by the number of shots or
by coherent errors. Since $w_0$ decreases exponentially with system size
for simple reference states, this is the generic situation for large
systems. Data-driven rules choose the threshold from the measured data
themselves~\cite{Cobos2026,Jain2026}, but cannot lower it below the
noise. OQSD has no threshold and therefore no such floor, and its
sampling cost grows more slowly with $w_0^{-1}$, with an exponent close to that of the floor
at $\eta=0.99$. Its exponent in $\varepsilon^{-1}$,
$\gamma\simeq2+2\nu/r_c$, grows as the gap closes, and a filling
fraction close to one, which lowers $\nu$ faster than $r_c$
(Sec.~\ref{sec:recursion_alone}), limits this growth.

\paragraph*{State preparation.}
The most direct use of OQSD is the preparation of the initial state of
QPE (Sec.~\ref{sec:prep}): a few iterations reduce the total time of QPE
by a factor of about ten to a few hundred on our benchmarks, without
prior knowledge of the ground-state energy or of the gap. The polynomial
used for this preparation is a classical choice, independent of the
method that measured the data, since the moments $\mu_k$ and the
coefficients $a_n$ determine each other. We measure its quality by the
efficiency $G=F/(w_0\Lambda_r^2)=|r(z_0)|^2/\Lambda_r^2\leq1$, the ratio of
the probability that one attempt yields the ground state to its largest
possible value $w_0$, Eq.~\eqref{eq:fidelity_bound}. From the N\'eel
state, the Ritz vector without threshold, identical for OQSD and
real-time QKD at equal dimension, has $\Lambda_r^2$ growing exponentially
with the dimension, and $G$ is many orders of magnitude below one at the
dimension that reaches $\varepsilon=10^{-6}$. The thresholded Ritz
vector, which can also be computed from the coefficients of OQSD, keeps
$G$ of order $0.05$ or above at $\delta=10^{-4}$, with an infidelity
limited by the threshold, in agreement with Refs.~\cite{Lee2026,Park2026}.
In the hybrid scheme of Sec.~\ref{sec:prep} the preparation attempts are
a small part of the cost, so Fig.~\ref{fig:hybrid} depends little on
this choice. What OQSD cannot avoid is the cost of the measurements:
each coefficient $a_n$ requires the vector $\ket{q_n}$ itself, with its
full normalization $\Lambda_n$.

\paragraph*{Outlook.}
OQSD thus provides orthonormal Krylov vectors and the ground-state
energy with the propagator as the only quantum operation, without
threshold, down to very small ground-state weights, and a low-cost
preparation of the initial state of QPE. Its sampling cost is set by the
ratio $\nu/r_c$, and how this ratio grows with system size is the main
open question. Others are the effect of coherent errors, a stopping
criterion that remains reliable at small weight, and a comparison in
gates.

\begin{acknowledgments}
This work was supported in part by the Maison du Quantique de
Nouvelle-Aquitaine ``HybQuant'', as part of the HQI initiative and France 2030, under the French National Research Agency (ANR) grant ANR-22-PNCQ-0002 and the PEPR Quantique under Grant No. ANR-23-PETQ-0006.

Claude (Anthropic; Opus~5.5 and Fable~5.2) was used to assist with code development, numerical and algebraic checks, figure preparation, literature review, and the drafting and editing of the manuscript. All AI-assisted material was reviewed and revised by the authors.
\end{acknowledgments}

\section*{Data availability}
{\raggedright
The code and the numerical data that support the findings of this
article are openly available at
\url{https://github.com/DrAlex26/orthogonal-quantum-szego-diagonalization}.
\par}

\appendix
\section{GQSP}
\label{app:gqsp}

\begin{figure}[t]
    \centering
    \includegraphics[width=\columnwidth]{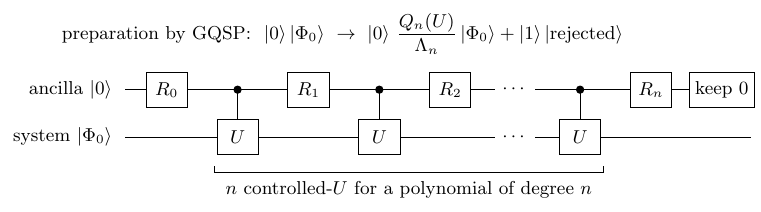}
    \caption{Preparation of the Krylov vector
    $\ket{q_n}=Q_n(U)\ket{\Phi_0}$ by GQSP. The $R_k$ are single-qubit
    rotations computed from the coefficients of $Q_n$.}
    \label{fig:circuits}
\end{figure}

\emph{The circuit.} GQSP~\cite{Motlagh2024} prepares $G(U)\ket{\Phi_0}$,
for a polynomial $G$ of degree $d$, with a single ancilla. The circuit,
see Fig.~\ref{fig:circuits}, alternates single-qubit rotations
$R_0,\dots,R_d$ on the ancilla with the controlled propagator
$A=\ket0\!\bra0\otimes U+\ket1\!\bra1\otimes1$:
\begin{equation}
    R_d\,A\,R_{d-1}\,A\cdots A\,R_0 .
\end{equation}
To see what it does, take an eigenstate of $U$ with eigenvalue $z$. On
it, $A$ acts on the ancilla only, as the $2\times2$ matrix
$\mathrm{diag}(z,1)$. The circuit is then a product of $2\times2$
matrices whose entries are polynomials in $z$ of degree at most $d$, and
it maps the ancilla state $\ket0$ to $G(z)\ket0+\widetilde G(z)\ket1$, with
$|G(z)|^2+|\widetilde G(z)|^2=1$ on the unit circle since the circuit is unitary.
Post-selecting the ancilla on $\ket0$ therefore applies $G(U)$ to the
system, with success probability $\|G(U)\ket{\Phi_0}\|^2$.

\emph{The angles.} Conversely, any polynomial of degree $d$ with
$|G|\leq1$ on the circle can be implemented~\cite{Motlagh2024,Sunderhauf2023}.
One first computes a complementary polynomial $\widetilde G$ with
$|\widetilde G|^2=1-|G|^2$ on the circle, then the rotations one at a time,
starting from $R_d$, each step lowering the degree by one. To prepare
$Q(U)\ket{\Phi_0}$ with $Q(z)=\sum_kc_kz^k$, one takes
$G=Q/\Lambda$, which requires $\Lambda\geq\max_{|z|=1}|Q(z)|$. The
success probability is $\|Q(U)\ket{\Phi_0}\|^2/\Lambda^2$. The choice
$\Lambda=\sum_k|c_k|$ of the main text satisfies this condition,
since $|Q(z)|\leq\sum_k|c_k|$ on the circle. On our benchmarks,
replacing it by the smallest allowed value, $\max_{|z|=1}|Q|$, changes
the total number of shots by less than a factor of two.

\emph{Controlled propagator from a time evolution.} The controlled-$U$
gate $A$ can be replaced by $e^{-iZ\otimes\widetilde H\tau/2}$, an
evolution of duration $\tau/2$ whose sign is set by the ancilla. Indeed
$e^{-iZ\otimes\widetilde H\tau/2}=(1\otimes U^{-1/2})A$, and $U^{-1/2}$
commutes with $A$ and with the rotations, so the circuit applies
$U^{-d/2}G(U)$ instead of $G(U)$. The extra factor multiplies each
eigencomponent by a phase: it changes neither the weights on the
eigenstates nor the expectation value of $U$, hence not the measured
$m_n$.

\emph{Check.} We simulated the circuit for a Krylov vector $\ket{q_n}$ of
an 8-site Hubbard chain: the post-selected state is
$Q_n(U)\ket{\Phi_0}/\Lambda_n$, the success probability is
$\Lambda_n^{-2}$, and the Hadamard test on this state returns the $m_n$
of Eq.~\eqref{eq:diag}.

\emph{Alternative: a linear combination of propagators.} Since
$\ket{q_n}=\sum_{k\leq n}c_{nk}U^k\ket{\Phi_0}$ is a sum of propagators, it can
also be prepared as a linear combination of unitaries
(LCU)~\cite{Childs2017}. An index register is prepared in
$\sum_{k\leq n}(|c_{nk}|/\Lambda_n)^{1/2}\ket{k}$, the phases of the $c_{nk}$ are
applied on it, and $U^k$ is applied controlled on the index $k$. After
the inverse preparation, post-selecting the index register on $\ket0$
leaves $Q_n(U)\ket{\Phi_0}/\Lambda_n$ with $\Lambda_n=\sum_{k\leq n}|c_{nk}|$,
the normalization used in the main text. Applying $U^{2^j}$ controlled
on the $j$-th index qubit costs between $n$ and $2n$ controlled-$U$.
LCU needs $\lceil\log_2(n+1)\rceil$ ancillas instead of one, but no
complementary polynomial: its angles follow directly from the $c_{nk}$.

\section{Proof of Eq.~(\ref{eq:kappa_lambda})}
\label{app:kappa}

The idea is the following: to build orthonormal vectors from a nearly
degenerate basis, large coefficients with compensating signs are
needed. The proof makes this quantitative in four steps.

\begin{figure*}[t]
    \centering
    \includegraphics[width=0.48\textwidth]{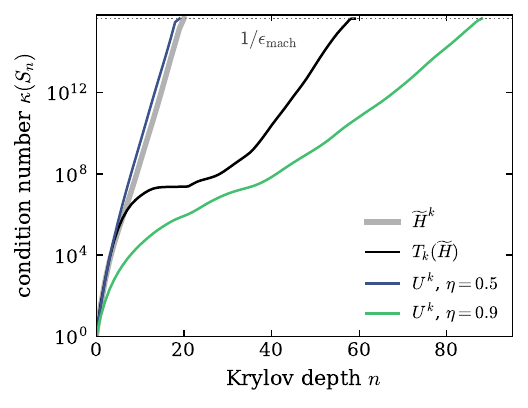}\hfill
    \includegraphics[width=0.48\textwidth]{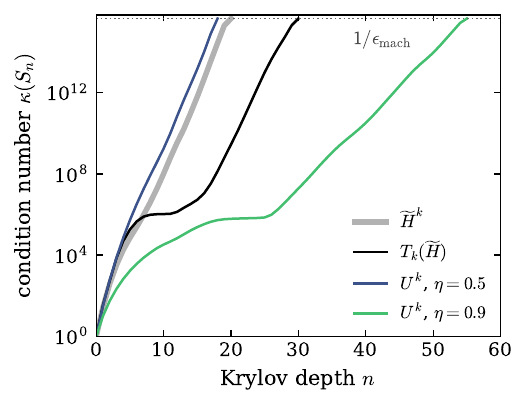}
    \caption{Condition number of the overlap matrix of non-orthogonal Krylov
    bases on the Hubbard chain (left) and on the $J_1$-$J_2$ model
    (right), Sec.~\ref{sec:numerics}: normalized
    monomials $\widetilde H^k\ket{\Phi_0}$, Chebyshev vectors
    $T_k(\widetilde H)\ket{\Phi_0}$, and time-evolved states
    $U^k\ket{\Phi_0}$ for $\eta=0.5$ and $0.9$. Curves are cut at the
    inverse machine precision.}
    \label{fig:conditioning}
\end{figure*}

\emph{Step 1: notation.} Let $B_n$ and $V_n$ be the matrices whose
columns are the basis vectors $\ket{b_0},\dots,\ket{b_n}$ and the
orthonormal vectors $\ket{q_0},\dots,\ket{q_n}$, and let $C_n$ be
the $(n+1)\times(n+1)$ lower-triangular matrix whose row $k$ contains
the coefficients $c_{kj}$, $j\leq k$, of
$\ket{q_k}=\sum_{j\leq k}c_{kj}\ket{b_j}$. For the time-evolved basis, row
$k$ is the list of coefficients of the polynomial
$Q_k(z)=\sum_{j\leq k}c_{kj}z^j$ of Sec.~\ref{sec:unitary}. For the
Chebyshev basis, it is the list of the coefficients of the Lanczos polynomial of
degree $k$ on the $T_j$. In both cases $\Lambda_k$ is the sum of the
moduli of the entries of row $k$. We assume $\|b_j\|\leq1$ and
$\|b_0\|=1$, which holds for the three bases of
Fig.~\ref{fig:conditioning}.

\emph{Step 2: the overlap matrix in terms of $C_n$.} The definition of
the $\ket{q_k}$ reads $V_n=B_nC_n^T$, and their orthonormality
$V_n^\dagger V_n=1$ gives
$\overline{C_n}\,B_n^\dagger B_n\,C_n^T=1$, i.e.
\begin{equation}
    S_n=B_n^\dagger B_n=\big(C_n^T\,\overline{C_n}\big)^{-1}.
\end{equation}
The eigenvalues of $C_n^T\overline{C_n}$ are the squared singular values
of $C_n$, so the smallest eigenvalue of $S_n$ is $1/s_{\max}^2$, with
$s_{\max}$ the largest singular value of $C_n$, and the condition number
$\kappa(S_n)=\lambda_{\max}(S_n)/\lambda_{\min}(S_n)$ becomes
\begin{equation}
    \kappa(S_n)=\lambda_{\max}(S_n)\,s_{\max}^2 .
\end{equation}
It remains to bound the two factors.

\emph{Step 3: the largest eigenvalue of $S_n$.} This factor is harmless.
It is at least the
diagonal element $\braket{b_0|b_0}=1$ and at most the trace
$\sum_{j\leq n}\|b_j\|^2\leq n+1$:
$1\leq\lambda_{\max}(S_n)\leq n+1$.

\emph{Step 4: the largest singular value of $C_n$.} This factor carries
the ill-conditioning. It is at least the
Euclidean norm of any row of $C_n$ and at most its Frobenius norm, the
square root of the sum of the squared Euclidean norms of the rows. Row
$k$ has at most $n+1$ entries and the sum of their moduli is
$\Lambda_k$, so its squared Euclidean norm lies between
$\Lambda_k^2/(n+1)$ (Cauchy-Schwarz) and $\Lambda_k^2$. Hence
$\max_{k\leq n}\Lambda_k^2/(n+1)\leq s_{\max}^2\leq\sum_{k\leq n}\Lambda_k^2$.

\emph{Conclusion.} Multiplying the lower bounds of steps 3 and 4, and
their upper bounds, gives Eq.~\eqref{eq:kappa_lambda}.

Fig.~\ref{fig:conditioning} shows
$\kappa(S_n)$ for the three bases on our benchmarks. The monomial basis
and the time-evolved basis at $\eta=0.5$ exceed the inverse machine
precision within a few tens of iterations, and on both benchmarks
$\kappa(S_n)/\Lambda_n^2$ stays of order one.

\section{Cost of one circuit}
\label{app:cost}

The depths of Sec.~\ref{sec:numerics} count calls to the Hamiltonian access: walk
operators of $\widetilde H$ for OQKD, propagators $U$ for the
recursion. Their cost in gates depends on how $H$ is given. We take a
decomposition into $N_{\mathrm P}$ Pauli strings with 1-norm $\lambda$
and compare two constructions, summarized in
Table~\ref{tab:circuitcost}.

\emph{From a block encoding.} The Pauli walk block-encodes $H/\lambda$
with $\mathcal O(N_{\mathrm P})$ T gates~\cite{Babbush2018}. OQKD needs a
walk of $\widetilde H=(H-c)/\Omega$, i.e.\ a normalization $\Omega$
instead of $\lambda$. Since $\Omega<\lambda$ in general, this requires
uniform spectral amplification, at a cost of about $\lambda/\Omega$
Pauli walks per call~\cite{Low2017}. The propagator
$U=e^{-i\tau\widetilde H}$ is an evolution under $H$ for a time
$\tau/\Omega$, which costs about $\tau\lambda/\Omega+\mathcal
O(\log1/\varepsilon)$ Pauli walks~\cite{Low2019,Berry2024}. The first
term is the largest phase, $\tau\lambda/\Omega$, that $U$ takes on the
spectrum of $H/\lambda$. The second is the number of additional terms
needed for an accuracy $\varepsilon$: the expansion coefficients, Bessel
functions $J_k(\tau\lambda/\Omega)$, decay faster than exponentially
beyond $k\simeq\tau\lambda/\Omega$. Per call, OQSD thus costs a
factor $\tau=\eta\pi$ more than OQKD, and it also needs more calls
(Sec.~\ref{sec:recursion_alone}).

\emph{From product formulas.} The propagator can also be built from $r$
product-formula steps, each made of $N_{\mathrm P}$ Pauli rotations,
with $r$ set by the Trotter error at the target
accuracy~\cite{Childs2021}. This construction needs no block encoding
and does not depend on $\lambda$. It is not available to OQKD, which
needs the walk operator itself. Spectral amplification of Hamiltonians written as sums
of squares~\cite{Low2025} lowers the cost of block encodings, and of
propagators built from them, but not of product formulas.

\begin{table}[!hb]
\caption{Cost of the deepest circuit as a function of the depth $D$, up
to constant and logarithmic factors. Columns: calls to the Hamiltonian access (walk or $U$), number of
Pauli walks (each $\propto N_{\mathrm P}$ T gates), number of
product-formula steps (each $N_{\mathrm P}$ rotations).}
\label{tab:circuitcost}
\begin{ruledtabular}
\begin{tabular}{llll}
 & calls & Pauli walks & Trotter steps \\
\hline
OQKD          & $D$ walks          & $D\,\lambda/\Omega$       & -- \\
OQSD & $D$ $U$'s        & $D\,\tau\lambda/\Omega$   & $D\,r$ \\
\end{tabular}
\end{ruledtabular}
\end{table}

\section{Estimating the spectral window}
\label{app:window}

\emph{First run.} Without any knowledge of the spectrum, the Pauli
decomposition gives a safe window: centered on the coefficient of the
identity, with the 1-norm $\lambda$ as half-width. We run OQSD
with this window and a nominal filling $\eta=0.95$. Since $\lambda$ is
larger than $\Omega_s$, the spectrum occupies only the fraction
$\eta\Omega_s/\lambda$ of the circle, about one half on the Hubbard
chain and one quarter on the $J_1$-$J_2$ model. After $n$ iterations, the
Ritz values of smallest and largest argument give estimates
$E_0^{(n)}$ and $E_{\max}^{(n)}$ of the two edges of the spectrum, and
$W_n=E_{\max}^{(n)}-E_0^{(n)}$ estimates its width $W=2\Omega_s$.

\begin{figure*}[t]
    \centering
    \includegraphics[width=\textwidth]{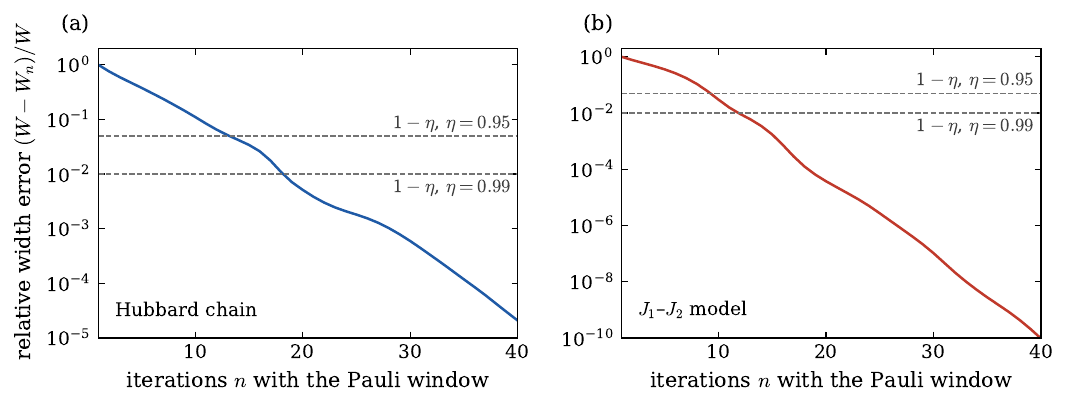}
    \caption{Estimation of the spectral width from OQSD run with
    the Pauli window (nominal $\eta=0.95$), without noise: relative error
    $(W-W_n)/W$ of the width $W_n$ between the Ritz values of largest and
    smallest argument after $n$ iterations. Dashed: $1-\eta$ for $\eta=0.95$
    and $0.99$, the largest relative error that leaves the spectrum
    inside the arc. (a) Hubbard chain, (b) $J_1$-$J_2$ model.}
    \label{fig:window}
\end{figure*}

\emph{Convergence of the edges.} Fig.~\ref{fig:window} shows the
relative error $(W-W_n)/W$. On both benchmarks the estimates approach
the edges monotonically and from inside, so that $W_n<W$ at every iteration.
A window of half-width $W_n/2$, used with a nominal filling $\eta$,
still contains the spectrum as long as this error is below $1-\eta$
(dashed lines). For $\eta=0.99$ this takes fewer than twenty iterations on
both benchmarks. The upper edge converges more slowly on the Hubbard
chain, where the top of the spectrum is dense, than on the
$J_1$-$J_2$ model, where it is an isolated level.

\emph{Safety margin.} Since $W$ is unknown, the estimated window must
be enlarged. A simple rule moves each edge outwards by three times its
change over the last three iterations. On both benchmarks, the resulting
window contains the spectrum at every iteration beyond the first few, and is
at most $1\%$ too wide after about twenty iterations.

\emph{Cost.} The cost of this first run comes mostly from its last
iterations, where $\Lambda_n$ grows quickly because the effective filling is
small. In the cost model of Eq.~\eqref{eq:shots}, with the edges
resolved to $1\%$ of $\Omega_s$, it stays below the cost of the main
run at $\varepsilon=10^{-6}$ on the Hubbard chain, but exceeds it
on the $J_1$-$J_2$ model, where the effective filling is smallest. We
have not optimized this preliminary phase. For instance, restarting it
once with a provisional window would raise the effective filling.

\section{Filling fraction close to one}
\label{app:eta_one}

\begin{figure*}[t]
    \centering
        \includegraphics[width=\textwidth]{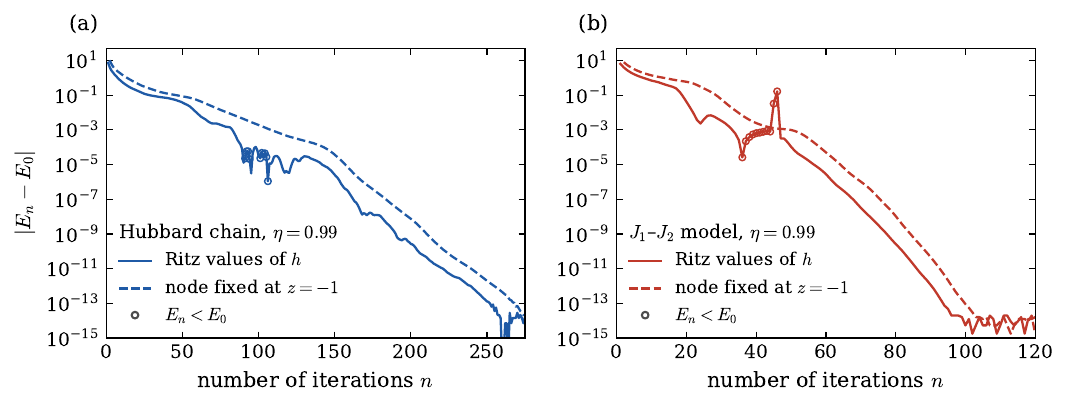}
        \caption{Readout at $\eta=0.99$, without noise, with the window of
    Sec.~\ref{sec:numerics}. Solid: Ritz values of the
    truncated matrix, Eq.~\eqref{eq:readout}. Dashed: unitary truncation
    with one node fixed at $z=-1$, which is discarded. Open circles:
    iterations where $E_n<E_0$. (a) Hubbard chain, (b) $J_1$-$J_2$ model.}
    \label{fig:eta_readout}
\end{figure*}

\emph{Convergence.} We follow OQSD at $\eta=0.95$ and $0.99$,
with the window of Sec.~\ref{sec:numerics}. On the Hubbard chain,
$\eta=0.99$ needs more iterations than $\eta=0.95$ but, in the cost model of
Eq.~\eqref{eq:shots}, several orders of magnitude fewer shots at
$\varepsilon=10^{-6}$. On the $J_1$-$J_2$ model, the number of shots no
longer decreases beyond $\eta=0.95$. At $\eta=0.99$, however, the
readout of Eq.~\eqref{eq:readout} is no longer monotonic, and some
readouts fall below $E_0$ (solid lines in Fig.~\ref{fig:eta_readout}).

\emph{Why readouts fall below $E_0$.} A Ritz value $z_j^{(n)}$ of the truncated
matrix $h^{(n)}$ is not an eigenvalue of $U$ but an average of them: with
$\ket{v}$ the normalized Ritz vector and $p_\ell\geq0$ its weights on the
eigenstates, $z_j^{(n)}=\braket{v|U|v}=\sum_\ell p_\ell z_\ell$ is a point inside
the disk. When the spectrum occupies less than half of the circle
($\eta<1/2$), the argument of such an average stays between the extreme
eigenphases, and the readout cannot go below $E_0$. For $\eta>1/2$ it
can: the ground state, close to the phase $\tau$, and the top of the
spectrum, close to $-\tau$, are neighbors across the short empty arc
around $-1$. A small weight of the top states in $\ket{v}$ then moves
$\arg z_j^{(n)}$ beyond the phase of the ground state, and
Eq.~\eqref{eq:readout} returns an energy below $E_0$, by at most half
the empty arc, $\Omega(1-\eta)/\eta$ in energy units. Discarding the
Ritz values whose modulus is well below one does not help: the chord between the two ends
of the arc lies at a distance $|\cos\tau|$ from the origin, close to
one.

\emph{Unitary truncation with a node in the empty arc.} The unitary
truncation of Sec.~\ref{sec:unitary} replaces the last coefficient $a_n$
by a number $\beta$ of unit modulus. Its eigenvalues are then on the
circle, and at most one of them lies in any arc that contains no
eigenvalue of $U$~\cite{Jones1989,Simon2007}. We choose $\beta$ so that
one eigenvalue is $z=-1$, the middle of the empty arc. Since $\beta$
enters only the last column of the truncated matrix,
$h^{(n)}_\beta=B-\bar\beta\,c\,e_n^{\mathsf T}$, with $B$ equal to
$h^{(n)}$ with its last column set to zero and
$c_j=a_{j-1}\prod_{m=j}^{n-1}\rho_m$ from Eq.~\eqref{eq:hessenberg},
the condition $\det(h^{(n)}_\beta+1)=0$ gives
$\bar\beta=1/[e_n^{\mathsf T}(B+1)^{-1}c]$. The property $|\beta|=1$ follows from
$|Q_n^*|=|Q_n|$ on the circle, and numerically holds to machine
precision. The node at $-1$ is discarded, and the energy is read from
the node of largest argument among the others. As long as the window
contains the spectrum, the empty arc contains $-1$ and therefore no
other node, so that this readout satisfies $E_n\geq E_0$ at every iteration.
It needs only the measured coefficients. Fig.~\ref{fig:eta_readout}
compares the two readouts: with the node fixed at $-1$, $E_n$
decreases at every iteration on both benchmarks and never goes below $E_0$,
at the price of a depth larger by about ten percent at
$\varepsilon=10^{-6}$, i.e.\ one to two orders of magnitude in shots. On the Hubbard chain, $\eta=0.99$ keeps its
advantage over $\eta=0.95$ with either readout. The same choice makes the edge estimates of
Appendix~\ref{app:window} safe for any filling. We have not tested this
readout with statistical noise, for which the bound $E_n\geq E_0$ holds
for the spectral measure defined by the measured coefficients rather
than for the true one.

\clearpage
\onecolumngrid

\section{Additional figures}
\label{app:figs}

\begin{figure}[h!]
    \centering
    \includegraphics[width=0.45\textwidth]{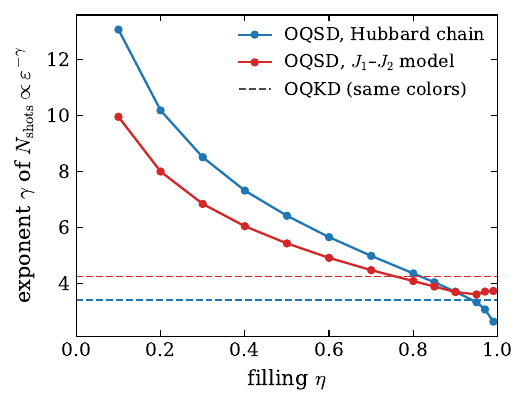}
    \caption{Exponent $\gamma$ of $N_{\mathrm{shots}}\propto
    \varepsilon^{-\gamma}$, fitted for
    $10^{-9}\leq\varepsilon\leq10^{-3}$, as a function of the filling
    $\eta$, on both benchmarks. Dashed: OQKD on the same model.}
    \label{fig:gamma}
\end{figure}

\begin{figure*}[h!]
    \centering
    \includegraphics[width=\textwidth]{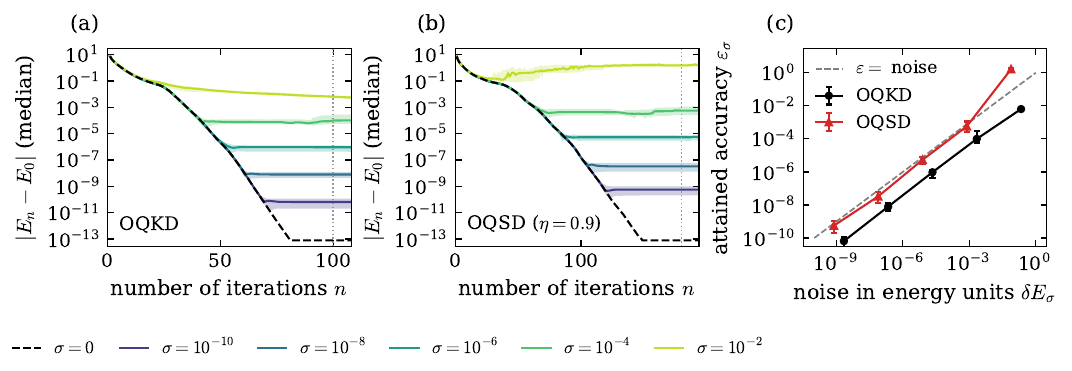}\\[2pt]
    \includegraphics[width=\textwidth]{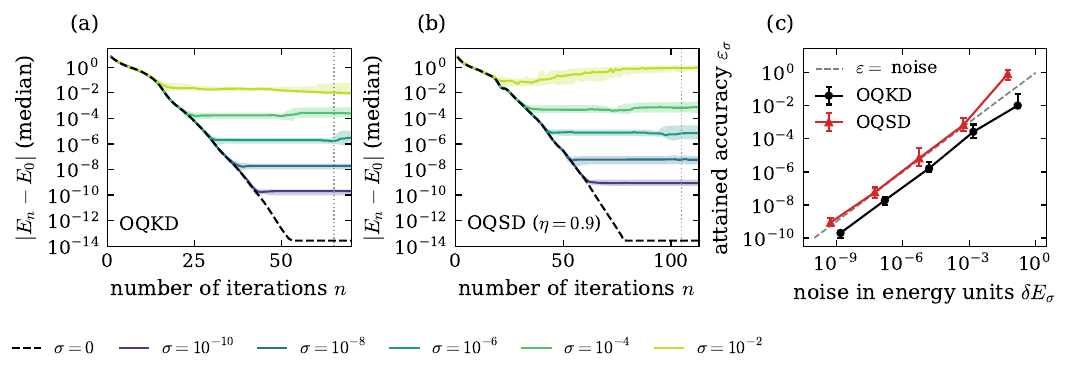}
    \caption{Effect of statistical noise of standard deviation $\sigma$ on
    the measured quantities (median over $32$ noise realizations, shaded:
    interquartile range), on the Hubbard chain (top) and on the
    $J_1$-$J_2$ model (bottom). (a) OQKD, (b) OQSD
    ($\eta=0.9$). (c) Accuracy attained at the depth marked by the
    dotted line in (a) and (b), as a function of the noise in
    energy units, $\delta E_\sigma=\Omega\sigma$ (OQKD) or $\Omega\sigma/\tau$
    (OQSD). Dashed: accuracy equal to the noise.}
    \label{fig:noise}
\end{figure*}

\begin{figure*}[h!]
    \centering
    \includegraphics[width=\textwidth]{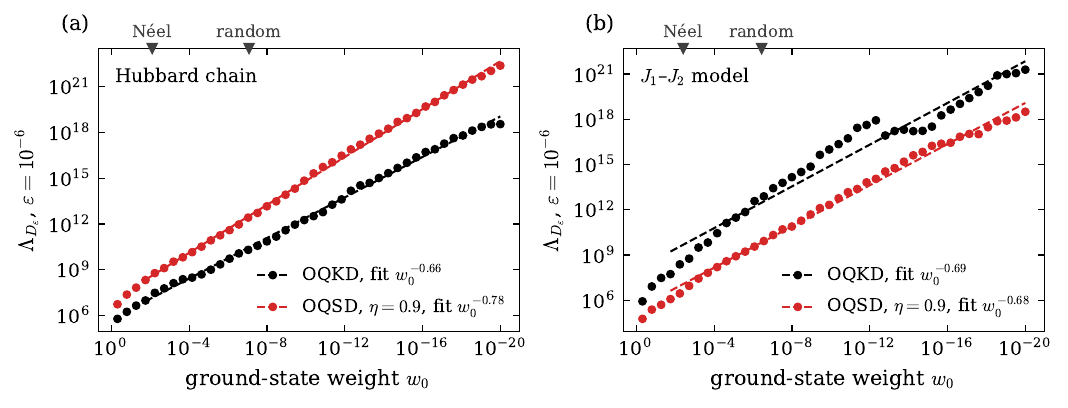}
    \caption{Normalization $\Lambda_{D_\varepsilon}$ at the depth that
    reaches $\varepsilon=10^{-6}$, as a function of the ground-state
    weight $w_0$ of the initial state $\ket{\Phi_0(w_0)}$, for OQKD and
    OQSD ($\eta=0.9$), without noise. (a) Hubbard chain,
    (b) $J_1$-$J_2$ model. Dashed: power-law fits for $w_0\leq0.03$.
    Triangles on the top axis: weight of the N\'eel state and mean weight
    $1/\dim$ of a random state of the same symmetry sector.}
    \label{fig:w0}
\end{figure*}

Figs.~\ref{fig:gamma}, \ref{fig:noise} and \ref{fig:w0} support
Sec.~\ref{sec:recursion_alone}: the exponent $\gamma$ as a function of
the filling fraction, the effect of statistical noise on the two
recursions, and the normalization at convergence as a function of the
initial weight.

\clearpage
\twocolumngrid
\bibliography{unitary_lanczos_refs}

\end{document}